\documentclass[journal]{IEEEtran}
\usepackage{amsmath,amssymb}
\usepackage{cite}

\usepackage[british]{babel}

\usepackage{graphicx}
\graphicspath{{figures/}}
\usepackage{bm}
\usepackage{booktabs}
\providecommand{\arraybackslash}{\let\\\tabularnewline}
\newcommand{\rr}{\raggedright\arraybackslash}
\usepackage{xcolor}
\usepackage{tikz}
\usetikzlibrary{arrows.meta,calc}
\definecolor{famVar}{HTML}{FDEAF2}
\definecolor{famKer}{HTML}{E3F4FD}
\definecolor{famRes}{HTML}{D8F6F4}
\definecolor{famLin}{HTML}{EEEAFD}
\definecolor{famQnt}{HTML}{FFF3D6}
\definecolor{famAIQ}{HTML}{E7F5E1}
\newlength{\famH}
\newcommand{\fampanel}[4]{\parbox[t]{3.01cm}{\scriptsize\raggedright
  {\footnotesize\bfseries #1\par}\vspace{5pt}%
  \ignorespaces#2\par\vspace{4pt}%
  \textbf{Scaling:} \ignorespaces#3\par\vspace{4pt}%
  \textbf{Suited to:} \ignorespaces#4\par}}
\usepackage[colorlinks=true,linkcolor=blue!50!black,citecolor=blue!50!black,urlcolor=blue!50!black]{hyperref}

\newcommand{\ket}[1]{\lvert #1\rangle}
\newcommand{\bra}[1]{\langle #1\rvert}
\newcommand{\braket}[2]{\langle #1\vert #2\rangle}
\newcommand{\proj}[1]{\ket{#1}\!\bra{#1}}
\newcommand{\expval}[1]{\langle #1\rangle}
\newcommand{\Tr}{\operatorname{Tr}}
\newcommand{\E}{\mathbb{E}}
\newcommand{\Var}{\operatorname{Var}}
\newcommand{\vx}{\bm{x}}
\newcommand{\vth}{\bm{\theta}}
\newcommand{\calH}{\mathcal{H}}
\newcommand{\calO}{\mathcal{O}}
\newcommand{\ii}{\mathrm{i}}
\newcommand{\ee}{\mathrm{e}}

\addto\captionsbritish{}

\begin{document}

\title{Quantum Machine Learning: Promise, Reality, and Roadmap}

\author{Mostafizur~Rahaman~Laskar*,~\IEEEmembership{Senior~Member,~IEEE},
        Sajad~Daei,~\IEEEmembership{Senior~Member,~IEEE},
        G\'{a}bor~Fodor,~\IEEEmembership{Fellow,~IEEE},
        and~Mikael~Skoglund,~\IEEEmembership{Fellow,~IEEE}%
\thanks{M.~R.~Laskar, S.~Daei, G.~Fodor, and M.~Skoglund are with Information Science and Engineering, KTH Royal Institute of Technology, Stockholm, Sweden. G.~Fodor is also with Ericsson, Sweden. M.~R.~Laskar was on leave of absence from IBM Quantum during this work.}%
\thanks{*Corresponding author's email: morl@kth.se}}

\maketitle

\begin{abstract}

Quantum machine learning (QML) addresses learning tasks such as classification, forecasting, generative modelling, and decision-making using the laws of quantum mechanics. Whether it can perform such tasks better than classical methods remains an open question. At present, QML does not replace classical machine learning tools, and no general practical advantage has been established. Progress requires rethinking the computational model itself, namely how data are accessed, which structure is exploited, and what is measured. In this article, we examine the conditions under which a quantum model can improve a learning task and the associated cost, from near-term machines to fault-tolerant quantum computers. The linearity of the Born rule, the sampling cost of measurement, the Holevo bound, decoherence, and concentration of measure determine the learning capability of a quantum model and its resource requirements. On this basis, we analyse data encoding, quantum linear algebra and its dequantisation, variational circuits, quantum kernels, reservoir computing, and generative models. We further review learning from quantum data and the use of classical machine learning in quantum technologies. Theoretical advances, numerical evidence, hardware demonstrations, and applications are reported, and selected experiments are discussed together with their classical baselines. Particular attention is given to the conditions for quantum-enhanced learning, such as few training samples, constrained parameter budgets, structured data, data of quantum origin, and weak physical signals. Finally, we present a staged roadmap of QML algorithms, organised by hardware generation from noisy processors to fault-tolerant devices, which indicates where quantum benefits for learning are likely to appear.
\end{abstract}

\begin{IEEEkeywords}
Quantum machine learning, quantum computing, variational quantum algorithms, quantum kernel methods, quantum reservoir computing, quantum generative models, quantum linear algebra, fault-tolerant quantum computing.
\end{IEEEkeywords}

\section{Introduction}\label{sec:intro}

Machine learning (ML) has become a standard tool in science and engineering. It is used to classify signals, forecast time series, design molecules, detect symbols in wireless receivers, analyse data from large physics experiments, and process natural language \cite{Carleo2019RMP}. In parallel, programmable quantum processors with tens to hundreds of qubits, analogue quantum simulators, quantum sensors, and quantum networks have become available in recent years \cite{Preskill2018NISQ,Bharti2022RMP}. On such devices, data are represented as quantum states and processed by quantum operations composed of gates in a circuit \cite{NielsenChuang2010}. This development raises two research questions, namely whether a quantum device can act as a learning machine that is better suited to some problems than a classical one, and whether ML can assist in building, operating, and characterising quantum devices.

\begin{figure*}[t]
\centering
\begin{tikzpicture}[x=1cm, y=1cm, font=\footnotesize,
    >={Stealth[length=1.7mm,width=1.3mm]},
    blk/.style={draw, line width=0.6pt, rounded corners=2pt, minimum width=2.6cm,
                minimum height=1.25cm, align=center, inner sep=2pt},
    frame/.style={draw, line width=0.8pt, rounded corners=4pt},
    flow/.style={->, line width=0.6pt},
    lab/.style={font=\footnotesize, inner sep=1.5pt}]
\draw[frame] (0,3.55) rectangle (11.45,6.15);
\node[anchor=north west, font=\footnotesize\bfseries, inner sep=0pt] at (0.15,6.02) {Quantum processor};
\node[blk] (enc) at (1.45,4.6)  {Encoding\\ $\ket{\psi(\vx)}$};
\node[blk] (sim) at (5.65,4.6) {Evolution\\ $U(\vth)$};
\node[blk] (mea) at (9.85,4.6)  {Measurement\\ $\{p_i,\ket{i}\}$};
\draw[flow] (enc) -- (sim);
\draw[flow] (sim) -- (mea);
\draw[frame] (0,-1.35) rectangle (11.45,2.45);
\node[anchor=south west, font=\footnotesize\bfseries, inner sep=0pt] at (0.15,-1.22) {Classical computer};
\node[blk] (dat) at (1.45,1.6)  {Classical data\\ $\{\vx,y\}$};
\node[blk] (opt) at (5.65,1.6) {Classical optimiser\\ $\min_{\vth}\mathcal{L}(\vth)$};
\node[blk, minimum width=2.8cm] (fea) at (9.85,1.6)  {Estimated features\\ $\langle Z_i\rangle$ or $k(\vx,\vx')$};
\node[blk, minimum width=2.8cm] (out) at (9.85,-0.45) {Classical readout\\ $\hat{y}=\sum_i w_i\langle Z_i\rangle$};
\draw[flow] (dat.north) -- node[lab, right] {$\vx$} (enc.south);
\draw[flow] (opt.north) -- node[lab, right] {$\vth$} (sim.south);
\draw[flow] (mea.south) -- node[lab, right] {samples} (fea.north);
\draw[flow] (dat) -- node[lab, above] {$y$} (opt);
\draw[flow] (fea) -- node[lab, above] {$\mathcal{L}$} (opt);
\node[lab, anchor=north] at ($(opt.east)!0.5!(fea.west)$) {parametric};
\draw[flow] (fea.south) -- node[lab, left] {non-parametric} (out.north);
\draw[flow] (dat.south) |- node[lab, above, pos=0.75] {$y$} (out.west);
\definecolor{tisPink}{HTML}{F6D3E2}
\definecolor{tisRim}{HTML}{B8336A}
\definecolor{tisNuc}{HTML}{7A3FB0}
\definecolor{tisDark}{HTML}{2E1A6E}
\definecolor{tsGreen}{HTML}{1A9E73}
\definecolor{tsDark}{HTML}{0E6B4C}
\definecolor{tsLight}{HTML}{5CC79E}
\definecolor{fcOrange}{HTML}{E08A00}
\begin{scope}[shift={(14.45,4.55)}]
  \begin{scope}
    \clip (0,0) circle (1.15);
    \fill[tisPink!45] (-1.5,-1.5) rectangle (1.5,1.5);
    \pgfmathsetseed{7}
    \foreach \i in {-5,...,5}{\foreach \j in {-5,...,5}{
      \pgfmathsetmacro{\cx}{0.24*\i+0.05*rand}
      \pgfmathsetmacro{\cy}{0.24*\j+0.05*rand+0.12*mod(\i,2)}
      \pgfmathsetmacro{\side}{\cx-\cy}
      \ifdim\side pt<0.05pt
        \filldraw[draw=tisRim, fill=tisPink, line width=0.3pt] (\cx,\cy) circle (0.095);
        \fill[tisNuc] (\cx,\cy) circle (0.03);
      \else
        \filldraw[draw=tisRim, fill=tisPink!60, line width=0.3pt] (\cx,\cy) circle (0.1);
        \fill[tisDark, rotate around={45*rand:(\cx,\cy)}] (\cx,\cy) ellipse (0.075 and 0.055);
      \fi}}
    \draw[fcOrange, line width=0.9pt, dash pattern=on 2pt off 1.5pt] (-1.3,-1.2) -- (1.3,1.4);
  \end{scope}
  \draw[tisRim, line width=0.9pt] (0,0) circle (1.15);
  \node[anchor=north, align=center, font=\footnotesize] at (0,-1.22) {Classification of tissue images};
\end{scope}
\begin{scope}[shift={(14.45,0.45)}]
  \begin{scope}
    \clip (0,0) circle (1.15);
    \fill[tsGreen!7] (-1.5,-1.5) rectangle (1.5,1.5);
    \foreach \yy in {-1.2,-0.8,...,1.2} \draw[tsGreen!18, line width=0.3pt] (-1.5,\yy) -- (1.5,\yy);
    \draw[tsGreen!70, line width=0.4pt, dash pattern=on 1.5pt off 1.5pt] (0.2,-1.3) -- (0.2,1.3);
    \foreach \ph/\off in {0/0.55, 120/0, 240/-0.55}{
      \fill[tsGreen!20, domain=0.2:1.25, samples=20, smooth]
        plot (\x,{\off+0.32*sin(190*\x+\ph)+0.06+0.12*(\x-0.2)}) --
        plot[domain=1.25:0.2] (\x,{\off+0.32*sin(190*\x+\ph)-0.06-0.12*(\x-0.2)}) -- cycle;}
    \foreach \ph/\off/\col in {0/0.55/tsGreen, 120/0/tsDark, 240/-0.55/tsLight}{
      \draw[\col, line width=0.7pt, domain=-1.25:0.2, samples=40, smooth] plot (\x,{\off+0.32*sin(190*\x+\ph)});
      \foreach \t in {-1.05,-0.85,...,0.05}
        \filldraw[draw=\col, fill=white, line width=0.4pt] (\t,{\off+0.32*sin(190*\t+\ph)}) circle (0.04);
      \fill[\col] (0.2,{\off+0.32*sin(190*0.2+\ph)}) circle (0.055);
      \draw[fcOrange, line width=0.8pt, dash pattern=on 2pt off 1.5pt, domain=0.2:1.25, samples=20, smooth]
        plot (\x,{\off+0.32*sin(190*\x+\ph)});}
  \end{scope}
  \draw[tsGreen, line width=0.9pt] (0,0) circle (1.15);
  \node[anchor=north, align=center, font=\footnotesize] at (0,-1.22) {Forecasting of gene-\\ expression time series};
\end{scope}
\end{tikzpicture}
\caption{Workflow of a simplified quantum learning model. The quantum processor carries out three stages, namely encoding of the input into a state $\ket{\psi(\vx)}$, evolution under $U(\vth)$, and measurement, which yields outcomes $\ket{i}$ with probabilities $p_i$. From the measurement samples, the classical computer estimates features $\langle Z_i\rangle$ or kernel values $k(\vx,\vx')$. In parametric models, a loss $\mathcal{L}(\vth)$ built from these estimates and the labels $y$ is minimised by a classical optimiser, which updates $\vth$. In non-parametric models, the quantum stages are fixed and only a classical readout is trained on the estimated features and the labels. The right-hand side shows examples of two basic tasks, namely classification of tissue images \cite{ray2024hybrid} and forecasting of gene-expression time series \cite{xia2023configured}.}
\label{fig:landscape}
\end{figure*}
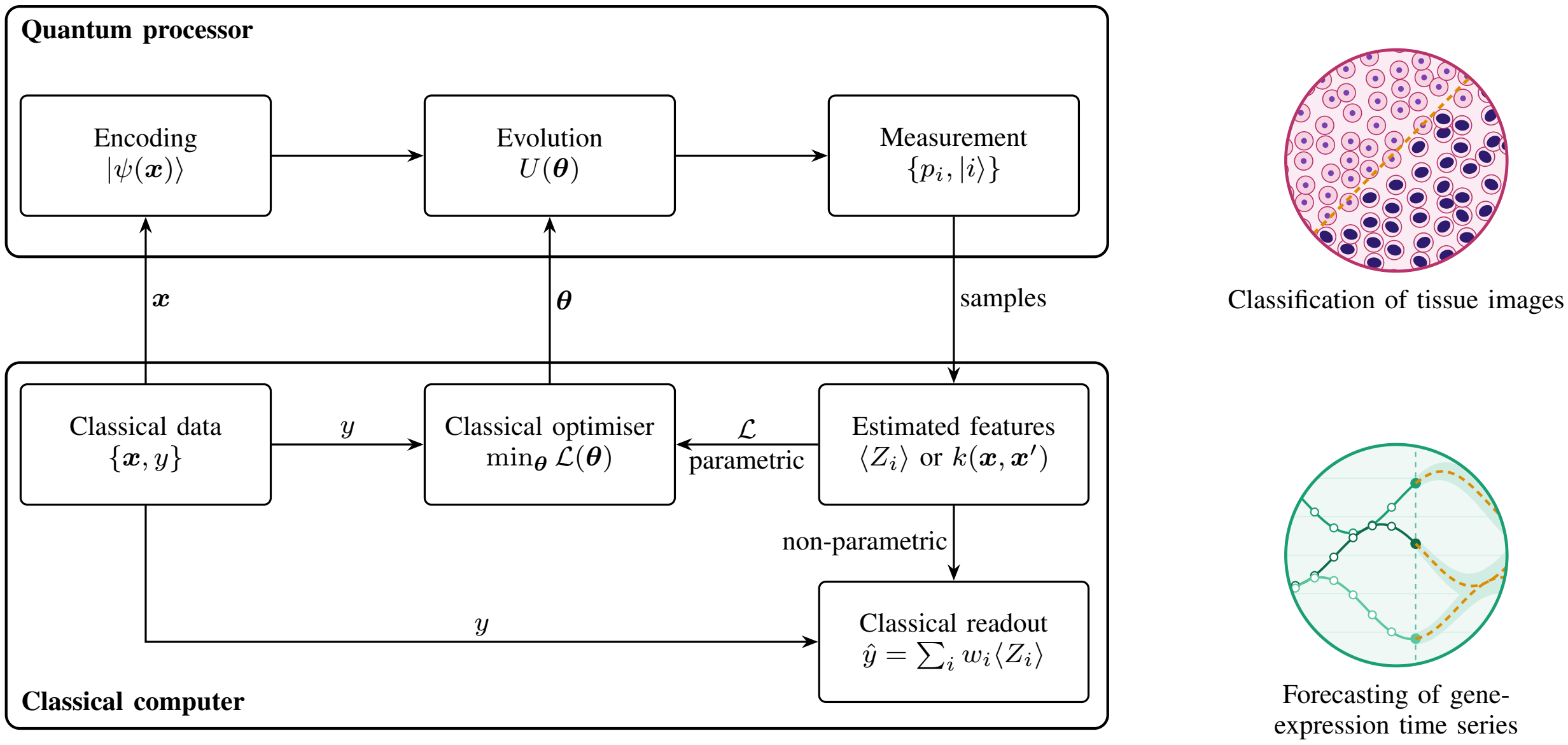

Quantum machine learning (QML) studies both questions (Fig.~\ref{fig:landscape}) \cite{Biamonte2017,DunjkoBriegel2018,SchuldPetruccione2021,Cerezo2022NCS}. In the first direction, quantum circuits and quantum dynamical systems are used as learning models, for data that are either classical, such as images, time series, molecular descriptors, and radio-frequency signals, or quantum, such as states produced by experiments, simulators, or sensors. In the second direction, classical ML is used to decode quantum error-correcting codes, to calibrate and control qubits, to compile circuits, and to represent quantum states \cite{Alexeev2025AI4QC,Bausch2024AlphaQubit}. A third direction concerns the theory of learning under the laws of quantum mechanics, for example, the number of experiments required to learn a property of a quantum system and its reduction by coherent quantum memory \cite{Huang2022Science,ChenCotlerHuangLi2021}.

The field has developed in three phases. The first phase, from 2008 to 2016, proposed exponential speedups for linear-algebra tasks such as solving linear systems, principal component analysis, and support vector machines \cite{HHL2009,Lloyd2014qPCA,Rebentrost2014QSVM}. A careful analysis of the input and output assumptions of these algorithms \cite{Aaronson2015}, and later the discovery of quantum-inspired classical algorithms \cite{Tang2019,Tang2021qPCA,Chia2022JACM}, showed that a large part of the claimed speedup originated from the assumptions on data access. The second phase, from 2017 to 2022, focused on parameterised quantum circuits that can be executed on noisy intermediate-scale quantum (NISQ) hardware \cite{Preskill2018NISQ,Mitarai2018,Havlicek2019,SchuldKilloran2019,Cerezo2021VQA}. The results of this phase showed that the exponentially large dimension of the Hilbert space is not sufficient to improve the learning performance. In sufficiently random circuits, concentration of measure makes gradients and kernel values exponentially small \cite{McClean2018,Cerezo2021CostBP,Thanasilp2024Concentration,Larocca2025BPReview}. The current phase, from 2022 onward, is characterised by rigorous separations for learning from quantum data, some of which have been demonstrated experimentally \cite{Huang2022Science}, by a critical reassessment of the classical simulability of trainable quantum models \cite{Cerezo2025Simulability,Bermejo2026QCNN}, and by hardware experiments that execute learning workflows on one hundred qubits or more \cite{Kornjaca2024QRC,Agliardi2025Kernels,Laskar2025QTS}.

Two practical constraints distinguish these experiments from the workloads of classical ML. First, training variational models directly on large image or natural-language datasets exceeds the capability of current processors. Depending on the encoding, the number of qubits or the number of gates grows with the input dimension (Sec.~\ref{sec:data_encoding}), and every gradient component is estimated from repeated measurements (Sec.~\ref{sec:hw_shots}). Second, the memory of a quantum learning model is difficult to access and to characterise. A projective measurement disturbs the state that stores the past inputs, and the stored information also fades under dissipation and noise. Online protocols based on weak measurements \cite{Mujal2023Weak}, or on mid-circuit measurement and reset \cite{Hu2024Temporal}, have been proposed to process a data stream without replaying its full history. Their realisation on hardware with a limited measurement budget remains challenging (Sec.~\ref{sec:reservoir}).

Beyond learning tasks, computational results of increasing scale have been reported for quantum processors. Quantum annealing has shown a scaling advantage over the best known classical heuristic in approximate optimisation of a family of spin-glass instances \cite{MunozBauza2025}. Sample-based diagonalisation has treated molecular systems beyond the reach of exact diagonalisation \cite{RobledoMoreno2025SQD}, and measured out-of-time-order correlators were reported to be beyond the reach of known classical algorithms \cite{GoogleQAI2025Echoes}. These results remain subject to further improvements in classical methods, and a public tracker records the candidates together with competing classical results \cite{AdvantageTracker}. At the time of writing, the tracker has no category for learning tasks. The roadmap of Sec.~\ref{sec:perspective} accordingly distinguishes the learning problems that match the structure and scale of current processors from those that require fault-tolerant quantum computing.

This review examines the conditions under which a quantum model is a suitable alternative for a learning problem that is currently solved with classical ML, the performance that can be expected on present hardware, and the requirements for a practical benefit. To this end, we identify the capabilities that quantum mechanics offers to a learning model, assess the results that have been proven, simulated, or demonstrated on hardware, and order the candidate algorithms by the resources they require, from noisy processors to fault-tolerant devices.

\subsection{Scope and contributions}\label{sec:intro_scope}

Several reviews have addressed parts of this field. Authors in~\cite{Biamonte2017} gave an early overview of quantum algorithms for learning; ML and artificial intelligence in the quantum domain were reviewed in~\cite{DunjkoBriegel2018}; ML for the physical sciences was reviewed in~\cite{Carleo2019RMP}; variational and NISQ algorithms were reviewed in~\cite{Cerezo2021VQA,Bharti2022RMP}; challenges and opportunities were discussed in~\cite{Cerezo2022NCS}; QML algorithms from NISQ devices to fault tolerance were reviewed in~\cite{WangLiu2024QML}; barren plateaus were reviewed in~\cite{Larocca2025BPReview}; and artificial intelligence for quantum computing was reviewed in~\cite{Alexeev2025AI4QC}. A textbook treatment is given in~\cite{SchuldPetruccione2021}. Table~\ref{tab:reviews} compares the scope of these works with that of the present review.

\begin{table*}[t]
\centering
\caption{Scope of earlier reviews and relation to the present review}
\label{tab:reviews}
\begin{tabular}{@{}p{4.21cm}p{6.52cm}p{6.52cm}@{}}
\toprule
\rr Review  & \rr Main scope  & \rr Extension in the present review\\
\midrule
\rr \cite{Biamonte2017}  & \rr Quantum algorithms for learning, with emphasis on linear algebra  & \rr Dequantisation, trainability theory, and experiments with about one hundred qubits, all of which postdate that review\\
\addlinespace[2pt]
\rr \cite{DunjkoBriegel2018}  & \rr ML and artificial intelligence in the quantum domain, in both directions  & \rr Separations with quantum memory, classical shadows, and classical simulability\\
\addlinespace[2pt]
\rr \cite{Carleo2019RMP}  & \rr ML applied to the physical sciences  & \rr Quantum models as the learning machines\\
\addlinespace[2pt]
\rr \cite{Cerezo2021VQA,Bharti2022RMP}  & \rr Variational and NISQ algorithms, including optimisation and chemistry  & \rr Learning tasks only; non-variational models and fault-tolerant methods\\
\addlinespace[2pt]
\rr \cite{Cerezo2022NCS}  & \rr Challenges and opportunities of QML  & \rr Derivation of the main results from physical principles; assessment by type of evidence\\
\addlinespace[2pt]
\rr \cite{WangLiu2024QML}  & \rr QML algorithms for NISQ and fault-tolerant hardware, statistical learning theory  & \rr Assessment by type of evidence; hardware experiments reported since 2024; criteria for the relevance of quantum models\\
\addlinespace[2pt]
\rr \cite{Larocca2025BPReview}  & \rr Barren plateaus  & \rr One of several consequences of concentration, together with kernels and reservoirs\\
\addlinespace[2pt]
\rr \cite{Alexeev2025AI4QC}  & \rr Artificial intelligence for quantum computing  & \rr Summarised in Sec.~\ref{sec:ml4q}; the emphasis is on quantum models\\
\bottomrule
\end{tabular}
\end{table*}

The main contributions of this review are as follows.
\begin{itemize}
\item We organise the field around a small set of physical principles (Sec.~\ref{sec:physics}). Each model class is characterised by its underlying physical process, for example interference, density-matrix exponentiation, open-system dynamics, Born-rule sampling, or entangled measurements on several copies of a state, and by the associated measurement and resource cost.
\item We assess the main results by their type of evidence (Sec.~\ref{sec:intro_terms}) and separate proven results from numerical observations and hardware demonstrations.
\item We discuss the relevance of QML for classical learning problems (Sec.~\ref{sec:relevance}), including the mapping of a classical problem onto a quantum model, five candidate regimes for quantum-enhanced learning, and the limitations that currently prevent computational benefits.
\item We present a staged roadmap (Sec.~\ref{sec:perspective}) for possible quantum benefits in known learning problems, from noisy processors with about $10^2$ qubits to fault-tolerant devices.
\end{itemize}
Quantum annealing and the quantum approximate optimisation algorithm are outside the scope of this review. Tensor-network methods used as classical algorithms and quantum cryptography are also excluded, except where they bear directly on learning. Emphasis is placed on simulation studies and on hardware results obtained with superconducting processors, together with the related theory and its implications for possible near-term quantum benefits in learning problems.

Section~\ref{sec:physics} introduces the physical principles of quantum learning models, and Sec.~\ref{sec:data} discusses data encoding and access. Section~\ref{sec:linalg} reviews quantum linear-algebra methods, including density-matrix exponentiation, and their dequantisation. Sections~\ref{sec:variational} to~\ref{sec:generative} cover parameterised quantum models, quantum kernel methods, quantum reservoir computing and extreme learning machines, and quantum generative models. Section~\ref{sec:qdata} treats learning from quantum data and Hamiltonian learning, and Sec.~\ref{sec:ml4q} reviews ML for quantum technologies. Section~\ref{sec:hardware} discusses experimental implementation and benchmarking. Section~\ref{sec:relevance} discusses the relevance of QML for classical learning problems, Sec.~\ref{sec:applications} reviews applications across disciplines, and Sec.~\ref{sec:perspective} presents a perspective and roadmap. Section~\ref{sec:conclusions} concludes the review.

\subsection{Terminology and types of evidence}\label{sec:intro_terms}

The terms used in this review to describe quantum computational capabilities are defined in Table~\ref{tab:terms}. Three of these terms are closely related. Utility concerns the scale and reliability of a quantum computation, beyond-classical computation concerns the cost of reproducing it classically, and quantum advantage requires, in addition, a well-defined task and a comparison with the strongest classical methods.

\begin{table}[t]
\centering
\caption{Terminology used in this review}
\label{tab:terms}
\begin{tabular}{@{}p{2.42cm}p{5.96cm}@{}}
\toprule
\rr Term  & \rr Meaning in this review\\
\midrule
\rr Quantum speedup  & \rr An asymptotic reduction in running time relative to the best known classical algorithm for the same task, under the same input and output conventions.\\
\addlinespace[2pt]
\rr Provable separation  & \rr A proof that no classical algorithm within a stated model of time, samples, experiments, or memory can match a quantum algorithm. A separation is conditional if it relies on a complexity-theoretic or cryptographic assumption, and unconditional otherwise.\\
\addlinespace[2pt]
\rr Quantum advantage  & \rr A demonstrated case in which a quantum device solves a well-defined task better, faster, or at lower cost than any available classical method, verified against the strongest classical approaches. To our knowledge, no learning task on classical data of practical relevance has been shown to meet this standard.\\
\addlinespace[2pt]
\rr Beyond-classical computation  & \rr A quantum computation that known classical algorithms cannot reproduce with available resources, irrespective of whether its output is useful \cite{Arute2019}. The statement is relative to the best algorithm known at the time.\\
\addlinespace[2pt]
\rr Quantum utility  & \rr Reliable quantum computation at a scale beyond brute-force classical simulation, which in current experiments corresponds to the order of $10^2$ qubits and $10^3$ two-qubit gates, with results benchmarked against leading approximate classical methods \cite{Kim2023Utility}. Utility does not imply that classical methods are outperformed.\\
\addlinespace[2pt]
\rr Dequantisation  & \rr A classical algorithm that matches a quantum algorithm up to polynomial overhead under comparable data-access assumptions \cite{Tang2019}.\\
\addlinespace[2pt]
\rr Classical simulability  & \rr The existence of an efficient classical algorithm that reproduces the outputs, or the losses and predictions, of a quantum model to the required accuracy.\\
\bottomrule
\end{tabular}\\[3pt]
\parbox{\columnwidth}{\footnotesize The term ``quantum advantage'' is reserved for the strict sense given here and is otherwise avoided.}
\end{table}

Results in QML are supported by different types of evidence. The following four types are distinguished in this review.
\begin{itemize}
\item Theorem: A mathematical statement proved under stated assumptions, for example a sample-complexity lower bound or a bound on the variance of a gradient.
\item Numerical evidence: Classical simulation of quantum models, usually at small sizes, without a proof of how the behaviour scales.
\item Hardware demonstration: An experiment on a physical quantum device. We report the number of qubits, the task, and the classical baseline, where the original work states one.
\item Application-level evidence: The use of a method in a decision-relevant workflow, for example a decoder that runs on experimental data or a candidate molecule that has been synthesised and tested.
\end{itemize}
These types are complementary, and their order does not imply a ranking.

With this terminology, the present state of the field can be summarised as follows. For quantum data, exponential separations in the number of experiments are proven for specified task families and access models \cite{Huang2022Science,ChenCotlerHuangLi2021}, and finite-size experiments on purpose-designed tasks support them \cite{Huang2022Science}. For classical data, computational separations are proven for tasks built on cryptographic hardness \cite{LiuArunachalamTemme2021,ServedioGortler2004}, and further separations hold for quantum-generated labels, for restricted query models, and for shallow circuits (Sec.~\ref{sec:data_settings}). None of these separations concerns a standard practical dataset. For such datasets, the studies reviewed here do not establish a general advantage over strong classical baselines, either in systematic numerical benchmarks \cite{Bowles2024Benchmark} or in hardware experiments \cite{Agliardi2025Kernels}. ML for quantum technologies has reached the application level \cite{Bausch2024AlphaQubit}. The remaining sections examine these statements and their physical basis.

\section{Physical principles of quantum learning models}\label{sec:physics}

This section presents the principles of quantum physics that determine the capabilities and limitations of quantum learning models. These principles are used in the subsequent sections to interpret the reported results. Detailed treatments are given in~\cite{NielsenChuang2010}.

\subsection{Born rule and the linear structure of quantum models}\label{sec:phys_born}

The state of $n$ qubits is described by a density operator $\rho$, a positive semidefinite operator with unit trace on the Hilbert space $\calH=(\mathbb{C}^2)^{\otimes n}$ of dimension $d=2^n$. A pure state $\ket{\psi}$ corresponds to $\rho=\proj{\psi}$. Measurable quantities are represented by observables, i.e., Hermitian operators $O$, and the Born rule gives their expectation values as
\begin{equation}\label{eq:born}
\expval{O}_\rho=\Tr(O\rho).
\end{equation}
Many quantum learning models for classical data share a common structure. An input $\vx$ is encoded once into a state $\rho(\vx)$, the state is processed by an input-independent circuit or physical evolution $U(\vth)$ with trainable parameters $\vth$, and the expectation value of a fixed observable is measured. The model output is given by
\begin{equation}\label{eq:model}
f_{\vth}(\vx)=\Tr\!\big[O\,U(\vth)\rho(\vx)U(\vth)^\dagger\big]=\Tr\!\big[O_{\vth}\,\rho(\vx)\big],
\end{equation}
where $O_{\vth}=U(\vth)^\dagger O U(\vth)$ is the observable in the Heisenberg picture. Equation~\eqref{eq:model} is the reference case of this review, and it has three structural properties.

First, the model is linear in the encoded state. In this setting, any nonlinearity of the map $\vx\mapsto f(\vx)$ comes from the encoding $\vx\mapsto\rho(\vx)$, since the processing and the measurement act linearly on $\rho$. Hence, the model is linear in a feature space whose feature vectors are density operators, with the inner product $\Tr(A^\dagger B)$. This observation underlies the relation between variational models and kernel methods (Sec.~\ref{sec:kernels}).

Several common models are not covered by this reference case. With data re-uploading, the input enters the circuit several times, and $f$ is not linear in a single encoded state with a data-independent observable. Such a model can be written in linear form only in an enlarged feature space, for example with additional qubits that carry further copies of the encoded input \cite{Jerbi2023BeyondKernels}. Joint processing of $m$ copies gives functions that are linear in $\rho(\vx)^{\otimes m}$, i.e., polynomials of degree $m$ in $\rho(\vx)$. In a reservoir with memory, the state is updated linearly but depends on the whole input history (Sec.~\ref{sec:reservoir}). Finally, nonlinear classical post-processing of the measured features adds a nonlinearity outside the quantum device. In contrast, mid-circuit measurements with conditional operations preserve the linearity if the input enters only once, because they define a quantum channel.

Second, the ambient feature space is the real vector space of Hermitian operators, of dimension $4^n$. This dimension differs from two smaller quantities. The accessible feature dimension is the dimension of the span of the states $\rho(\vx)$ over the input domain, restricted to the observables that are actually measured. The statistical capacity of a trained model depends, in addition, on norm constraints, regularisation, and the shot budget. Consequently, neither the learning performance nor the classical hardness of a model can be inferred from the ambient dimension.

Third, the output is an expectation value, which is estimated from repeated measurements on a quantum device.

\subsection{Measurement statistics and sampling cost}\label{sec:phys_shots}

A single measurement of an observable $O=\sum_k o_k P_k$ with spectral projectors $P_k$ returns the eigenvalue $o_k$ with probability $\Tr(P_k\rho)$ and disturbs the state. Hence, expectation values are estimated by repeating the preparation and the measurement $N_{\mathrm{s}}$ times and averaging the outcomes, where each repetition is referred to as a quantum shot. For an observable with eigenvalues in $[-1,1]$, such as a Pauli operator, Hoeffding's inequality for independent shots gives
\begin{equation}\label{eq:shots}
\Pr\big(\lvert\hat f-f\rvert\ge\epsilon\big)\le 2\,\ee^{-N_{\mathrm{s}}\epsilon^2/2},
\end{equation}
so that $N_{\mathrm{s}}=\calO(\epsilon^{-2}\log\delta^{-1})$ shots are sufficient, although not always necessary, for additive precision $\epsilon$ with failure probability $\delta$. For a Pauli observable, the variance of the estimator is $(1-f^2)/N_{\mathrm{s}}$, and the statistical error scales as $N_{\mathrm{s}}^{-1/2}$. When $f$ is close to zero, the outcome variance is of order one, and distinguishing $f=\Delta$ from $f=0$ with independent repetitions of this measurement requires $\Omega(\Delta^{-2})$ shots.

A related problem arises in metrology, where the unknown is a parameter $\varphi$ of an evolution, such as a phase, and the resource is the number $M$ of uses of that evolution. Independent probes give an error $\propto M^{-1/2}$, referred to as the standard quantum limit, while entangled probes or repeated coherent application of the evolution can reach $\propto M^{-1}$, referred to as the Heisenberg limit \cite{GiovannettiLloydMaccone2006}. For a frequency, the corresponding resource is the total interrogation time. The two scalings can be compared only at equal resources, and both are relevant to Hamiltonian learning and quantum sensing (Sec.~\ref{sec:qdata}).

The sampling cost has two consequences for learning. First, every gradient, kernel entry, and prediction carries a statistical error, so that training is stochastic. Second, the cost depends on the required precision relative to the signal. For an estimator with outcome variance of order one, resolving a value of magnitude $2^{-n}$ requires a number of shots of order $4^n$. For a probability $p$ of this magnitude, estimated as the frequency of one outcome, a relative precision $\eta$ requires of the order of $1/(p\eta^2)=2^n/\eta^2$ shots. A fixed additive precision requires few shots in both cases, but it yields only an upper bound on the magnitude of the value. The cost of relative precision determines the practical cost of barren plateaus and kernel concentration (Secs.~\ref{sec:var_bp} and \ref{sec:kern_conc}).

\subsection{Hilbert-space dimension and the Holevo bound}\label{sec:phys_holevo}

The amplitudes of an $n$-qubit state form a vector of $2^n$ complex numbers. However, the information that can be retrieved from this vector is limited by the Holevo bound. If classical messages $x$ are encoded into states $\rho_x$ with prior probabilities $p_x$, the mutual information between the message and the outcome of any measurement is bounded by
\begin{equation}\label{eq:holevo}
I(X{:}Y)\le\chi=S\Big(\sum_x p_x\rho_x\Big)-\sum_x p_x S(\rho_x)\le n,
\end{equation}
where $S(\rho)=-\Tr\rho\log_2\rho$ is the von Neumann entropy \cite{Holevo1973}. Hence, without entanglement shared in advance, an $n$-qubit register returns at most $n$ bits per copy. Exponentially many amplitudes can influence a computation through interference, but a learning algorithm can extract only a small number of global properties from each copy of a state. Algorithms that output a quantum state (Sec.~\ref{sec:linalg}) are useful only when the required answer is such a property.

Quantum algorithms exploit the interference of computational paths, which amplifies some measurement outcomes and suppresses others, together with entanglement, which provides correlations that are absent in product states. For learning tasks, a benefit requires that the structure of the problem matches the operations that interference implements efficiently. For example, periodicity in group-structured data is detected efficiently by the quantum Fourier transform, and this is the origin of the separation discussed in Sec.~\ref{sec:kern_sep}.

\subsection{Decoherence and open-system dynamics}\label{sec:phys_noise}

Physical qubits interact with their environment. The resulting dynamics is described by quantum channels, i.e., completely positive trace-preserving maps $\mathcal{E}(\rho)=\sum_k K_k\rho K_k^\dagger$, with $\sum_k K_k^\dagger K_k=I$. A widely used model is the global depolarising channel, $\mathcal{D}_p(\rho)=(1-p)\rho+p\,I/d$. When this channel follows each of $L$ unitary layers, the expectation value of any traceless observable is reduced as
\begin{equation}\label{eq:depol}
\Tr\!\big[O\,\mathcal{D}_p^{L}(\rho)\big]=(1-p)^L\Tr(O\rho),
\end{equation}
where $\rho$ is the output state of the noiseless circuit. The signal thus decays exponentially with circuit depth. Local noise can have a similar effect under additional assumptions. Unitality of the channel does not guarantee this decay, since complete dephasing is unital and leaves every state that is diagonal in the dephasing basis unchanged. A sufficient condition is that the noise contracts every nonidentity Pauli operator. Authors in~\cite{Wang2021NIBP} considered local Pauli channels that act on all qubits before and after each layer and multiply the single-qubit operators $\sigma\in\{X,Y,Z\}$ by factors $q_\sigma$ with $\lvert q_\sigma\rvert<1$. For this noise model, the state approaches the maximally mixed state and the gradients of the cost function vanish exponentially in the number of layers.

Two consequences are relevant to the subsequent sections. First, under noise of this type, gradients and kernel values vanish with depth even for circuits that would be trainable without noise, a phenomenon referred to as noise-induced barren plateaus. Second, error mitigation can reduce the bias, but for broad classes of noise and protocols its sampling cost grows exponentially with depth \cite{Takagi2022Limits,Quek2024Limits}. In reservoir computing, by contrast, dissipation is a resource, since it provides the required fading memory (Sec.~\ref{sec:reservoir}).

\subsection{Concentration of measure}\label{sec:phys_conc}

Concentration of measure affects several of the model classes considered in this review. In high dimensions, smooth functions of random points on a sphere are nearly constant, as stated by L\'evy's lemma. For a state $\ket{\psi}$ drawn from the Haar measure on the unit sphere in $\mathbb{C}^{d}$ and any observable $O$, the first two moments are
\begin{align}\label{eq:haar}
\E\big[\bra{\psi}O\ket{\psi}\big]&=\frac{\Tr O}{d},\nonumber\\
\Var\big[\bra{\psi}O\ket{\psi}\big]&=\frac{\Tr(O^2)-(\Tr O)^2/d}{d(d+1)} .
\end{align}
For a nonidentity Pauli observable, $\Tr O=0$ and $\Tr O^2=d$, so the variance is $1/(d+1)=1/(2^n+1)$. Expectation values of Haar-random states thus concentrate exponentially around their mean, and the overlap of two independent random states, $\lvert\braket{\psi}{\phi}\rvert^2$, has mean $1/d$.

The same calculation applies approximately to a circuit family that forms an approximate unitary 2-design, that is, an ensemble that reproduces the first two moments of the Haar measure up to a small error. Random circuits built from a universal local gate set approach this property with increasing depth. For other circuit families, this convergence is not guaranteed, since conserved quantities, restricted gate sets, limited connectivity, and the distribution of the initial parameters can prevent the formation of a 2-design. Moreover, statements about exponentially small variances require an approximation error that is itself exponentially small. Where these conditions hold, they account for barren plateaus in variational models (Sec.~\ref{sec:var_bp}), exponential concentration of quantum kernels (Sec.~\ref{sec:kern_conc}), and the difficulty of extracting features from strongly scrambling reservoirs (Sec.~\ref{sec:reservoir}).

Concentration and classical hardness are distinct properties. The former concerns the magnitude of selected expectation values, and the latter the cost of computing the output of a circuit. A circuit can be hard to sample from while its local expectation values are concentrated and can be approximated classically, to fixed additive precision, by their mean. To reduce concentration, models can be structured by locality, symmetry, or problem knowledge, so that they explore a small and relevant part of the Hilbert space. Whether such structured models remain hard to simulate classically is an open question (Sec.~\ref{sec:var_sim}).

\section{Data encoding and access models}\label{sec:data}\label{sec:data_settings}

Learning problems can be classified according to whether the data and the processing device are classical (C) or quantum (Q) \cite{DunjkoTaylorBriegel2016}. The CC setting is conventional ML, including quantum-inspired classical algorithms. In the CQ setting, classical data are processed by a quantum device; most variational, kernel, and reservoir models belong to this setting. In the QC setting, classical algorithms learn from measurement records of quantum systems; tomography, neural-network decoders, and classical shadows (Sec.~\ref{sec:qdata}) belong to this setting. In the QQ setting, a quantum learner receives quantum states directly, for example from a sensor or a quantum simulator, and processes them coherently.

The known theoretical results depend on this setting. Exponential separations in the number of experiments are proven for QQ learning (Sec.~\ref{sec:qdata_memory}). For classical data, four cases are distinguished, since a separation proven in one case does not transfer to the others.
\begin{enumerate}
\item Classical records with classically generated labels, such as images or time series. The known computational separations for supervised learning rest on cryptographic hardness assumptions \cite{LiuArunachalamTemme2021,ServedioGortler2004}.
\item Classical descriptions with quantum-generated labels, where $\vx$ specifies a quantum process and the label is a measured expectation value. Here, a separation follows from the weaker assumption that quantum processes that are complete for polynomial-time quantum computation cannot be simulated by polynomial-size classical circuits \cite{Molteni2026}.
\item Quantum examples of a classical function, i.e., superpositions over inputs and labels. With quantum statistical queries to such examples, periodic neurons can be learned efficiently for non-uniform input distributions that include sufficiently broad Gaussians, whereas classical gradient-based algorithms require exponentially many samples in the Gaussian case \cite{Lewis2026}. No cryptographic assumption is used, but the quantum examples have to be prepared.
\item Coherent access to an environment, which underlies the quadratic reduction of interactions in reinforcement learning (Sec.~\ref{sec:var_rl}).
\end{enumerate}
A further result concerns representation power. A classification task defined by a noiseless constant-depth quantum circuit can be solved by classical neural networks of bounded connectivity only with logarithmic depth \cite{ZhangGong2024Shallow}. The physical cost of the interface between classical data and quantum states is discussed in the remainder of this section.

\subsection{Encoding of classical data}\label{sec:data_encoding}

An encoding, or feature map, is a map $\vx\mapsto\rho(\vx)=\proj{\psi(\vx)}$, where $\ket{\psi(\vx)}=V(\vx)\ket{0}$ is prepared by an encoding unitary $V(\vx)$. Four encodings are commonly used. Basis encoding writes a bit string $\vx$ into the computational basis state $\ket{\vx}$. Angle encoding uses each feature as a rotation angle, $V(\vx)=\bigotimes_j \ee^{-\ii x_j\sigma_j/2}$. Amplitude encoding stores a normalised vector in the amplitudes, $\ket{\psi(\vx)}=\sum_i x_i\ket{i}/\lVert\vx\rVert$. Hamiltonian encoding uses the features as parameters of a physical evolution, $V(\vx)=\ee^{-\ii H(\vx)t}$. Each of these encodings corresponds to a controlled quantum evolution whose control parameters are the data. For a single encoding step, the choice of encoding limits the function class of the model. In addition, amplitude encoding of an arbitrary vector of length $N$ requires circuits of size $\Omega(N)$ in general, which can remove any speedup in the subsequent processing.

The cost can be reduced substantially when the data have structure, but three operations are to be distinguished, namely preparing a state whose amplitudes are the data, implementing an operator whose entries are the data, and looking up data coherently in a memory (Sec.~\ref{sec:data_qram}). An efficient circuit for one of them does not imply an efficient circuit for the others. A representative case of the second operation is the evolution $\ee^{-\ii Vt}$ under a potential $V$ that is diagonal on a spatial grid of $2^n$ points. If the potential is well approximated by a polynomial of low degree $r$, the evolution can be implemented with $\calO(n^r)$ phase gates, since each monomial of the grid coordinate couples at most $r$ qubits. However, this circuit does not prepare the state $\sum_iV(x_i)\ket{i}$, which requires a further step, such as a block encoding with amplitude amplification, whose cost depends on the ratio of the largest to the root-mean-square value of $V$.

Encodings with entangling, data-dependent phases, such as the instantaneous quantum polynomial (IQP) feature map $V(\vx)=V_Z(\vx)H^{\otimes n}V_Z(\vx)H^{\otimes n}$ with $V_Z(\vx)=\exp\big[\ii\sum_j x_jZ_j+\ii\sum_{j<k}\phi(x_j,x_k)Z_jZ_k\big]$, were proposed because sampling from related circuits is believed to be classically hard \cite{Havlicek2019,BremnerMontanaroShepherd2016}. However, hardness of simulating an encoding is neither necessary nor sufficient for good learning performance (Sec.~\ref{sec:kernels}).

\subsection{Spectral characterisation of encoded models}\label{sec:data_fourier}

The functions that a quantum model can represent are determined by its encoding \cite{SchuldSweke2021,PerezSalinas2020}. Let a scalar feature $x$ enter through one gate $\ee^{-\ii xG}$ between input-independent operations, where the generator $G$ has eigenvalues $\lambda_1,\dots,\lambda_m$. The expansion of the measured expectation value in the eigenbasis of $G$ gives
\begin{equation}\label{eq:fourier}
f(x)=\sum_{\omega\in\Omega}c_\omega\,\ee^{\ii\omega x},\qquad \Omega=\{\lambda_j-\lambda_k\},
\end{equation}
where the coefficients $c_\omega=c_{-\omega}^*$ are determined by the rest of the circuit and by the observable. Thus, the model is a truncated Fourier series. Its frequency spectrum is fixed by the eigenvalue differences of the encoding generators, analogous to the transition frequencies in spectroscopy, while the trainable part controls only the amplitudes. A single Pauli rotation, $G=\sigma/2$, gives $\Omega=\{-1,0,1\}$, and data re-uploading with $L$ encoding steps gives integer frequencies up to $L$. The expressivity can thus be increased by re-uploading the data or by using generators with richer spectra, and universality results follow from this representation \cite{PerezSalinas2020,SchuldSweke2021}. The same Fourier structure also allows classical approximation of such models with random Fourier features \cite{Sweke2025RFF}.

\subsection{Quantum random-access memory and structured data access}\label{sec:data_qram}

Many algorithms in Sec.~\ref{sec:linalg} assume a quantum random-access memory (QRAM) that maps $\sum_i\alpha_i\ket{i}\ket{0}\mapsto\sum_i\alpha_i\ket{i}\ket{x_i}$ in time polylogarithmic in the number $N$ of stored items \cite{GiovannettiLloydMaccone2008}. A QRAM with $N$ memory cells requires $\Omega(N)$ physical components. Whether it can be queried coherently with polylogarithmic active cost, and with errors that do not grow with $N$, has been questioned \cite{JaquesRattew2025}. When the QRAM is counted as an active device whose hardware could alternatively be used for parallel classical computation, most asymptotic speedups of quantum linear algebra for classical data disappear \cite{JaquesRattew2025}. Hence, data input is a physical constraint on QML with classical data \cite{Aaronson2015}.

An alternative approach avoids generic memory access and exploits the known structure of the data matrix. In signal processing, covariance matrices of uniform linear arrays with uncorrelated sources are Toeplitz, and array steering matrices are Vandermonde. When such a matrix can be decomposed into a small number of sparse, efficiently simulable terms, the gate count of Hamiltonian simulation is lower than for an unstructured matrix of the same size \cite{Laskar2023Toeplitz,LASKAR_TCASI}. Such structure does not guarantee a polylogarithmic cost, since the cost depends on the number of terms, which grows with the bandwidth unless the coefficients decay, on coherent access to the coefficients, on the norm of the matrix, which sets the evolution time, and on the simulation error. The comparison should also include structured classical algorithms. A Toeplitz matrix of size $N$ is multiplied by a vector in $\calO(N\log N)$ operations with the fast Fourier transform, and a banded linear system is solved in time linear in $N$.

\subsection{Quantum data}\label{sec:data_quantum}

Quantum data are states or processes produced by physical systems, for example the output of a quantum simulator, the state of a sensor after interacting with a field, or a photon arriving through a quantum network. Quantum data differ from classical data in two respects. First, the no-cloning theorem prohibits the copying of unknown quantum states, so that each experiment yields a limited number of copies. Second, a measurement collapses the state, so that a learner that measures each copy separately loses coherent information that a learner with quantum memory could exploit. These properties are the origin of the separations in Sec.~\ref{sec:qdata}. They also make the interface between sensors and processors, called transduction, an important technological requirement for QQ learning.

\section{Quantum linear-algebra methods and dequantisation}\label{sec:linalg}

The first generation of QML algorithms was based on quantum subroutines for linear algebra. The subsequent analysis of these algorithms showed that any claim of a quantum speedup needs to be accompanied by its input and output assumptions.

\subsection{Matrix inversion by quantum phase estimation}\label{sec:linalg_hhl}

The Harrow-Hassidim-Lloyd (HHL) algorithm prepares a state proportional to $A^{-1}\ket{b}$ for a Hermitian $N\times N$ matrix $A$ and a normalised state $\ket{b}$ \cite{HHL2009}. We assume that $A$ is scaled such that its eigenvalues satisfy $1/\kappa\le\lvert\lambda_j\rvert\le1$, where $\kappa$ is the condition number. For the expansion $\ket{b}=\sum_j\beta_j\ket{u_j}$ in the eigenbasis of $A$, quantum phase estimation with the evolution $\ee^{\ii At}$ entangles each eigenvector with an estimate of its eigenvalue, $\sum_j\beta_j\ket{u_j}\ket{\tilde\lambda_j}$, analogous to the conversion of an energy into a phase in Ramsey spectroscopy. A rotation of an ancilla qubit controlled by the eigenvalue register,
\begin{equation}\label{eq:hhl}
\ket{\tilde\lambda_j}\ket{0}\mapsto\ket{\tilde\lambda_j}\Big(\sqrt{1-C^2/\tilde\lambda_j^2}\,\ket{0}+\frac{C}{\tilde\lambda_j}\ket{1}\Big),
\end{equation}
introduces the factor $1/\lambda_j$ into the amplitudes. The constant satisfies $0<C\le\min_j\lvert\tilde\lambda_j\rvert$, so that $C=\calO(1/\kappa)$. Uncomputing the eigenvalue register and finding the ancilla in $\ket{1}$ leaves the normalised state $A^{-1}\ket{b}/\lVert A^{-1}\ket{b}\rVert$, up to the error of the eigenvalue estimates. The probability of this outcome is $C^2\sum_j\lvert\beta_j\rvert^2/\lambda_j^2\ge C^2$, which is of order $\kappa^{-2}$ in the worst case, and amplitude amplification reduces the number of repetitions from $\calO(\kappa^2)$ to $\calO(\kappa)$. Eigenvalues that are too small to be resolved are removed by a filter in the original analysis. For an $s$-sparse matrix, the original running time, without the preparation of $\ket{b}$, is $\tilde{\calO}(\log(N)s^2\kappa^2/\epsilon)$. Later results are stated in terms of the number of queries to a block encoding of $A$, for which $\calO(\kappa\log\epsilon^{-1})$ is optimal \cite{Costa2022Optimal}. The two expressions can be compared only after the gate cost of the block encoding has been specified.

The logarithmic dependence on $N$ suggested exponential speedups for support vector machines \cite{Rebentrost2014QSVM} and recommendation systems \cite{KerenidisPrakash2017}. The author in~\cite{Aaronson2015} summarised the conditions under which such speedups hold: (i)~the state $\ket{b}$ can be prepared efficiently, which for classical data requires a QRAM or special structure; (ii)~the matrix $A$ is sparse, well conditioned, and efficiently simulable; (iii)~the output is a quantum state, from which only a few global properties can be read out (Sec.~\ref{sec:phys_holevo}); and (iv)~the comparison is made with the best classical algorithm under the same assumptions.

\subsection{Density-matrix exponentiation and quantum principal component analysis}\label{sec:linalg_qpca}

Quantum principal component analysis (qPCA), introduced in~\cite{Lloyd2014qPCA}, uses an unknown quantum state as the generator of a unitary evolution. Given copies of a density operator $\rho$, one can apply the unitary $\ee^{-\ii\rho t}$ to another state $\sigma$ without knowing $\rho$. The underlying identity uses the swap operator $\mathsf{S}$ on two registers. Since $\mathsf{S}^2=I$, we have $\ee^{-\ii\mathsf{S}\Delta t}=\cos\Delta t\,I-\ii\sin\Delta t\,\mathsf{S}$, and tracing out the register that holds $\rho$ gives
\begin{align}\label{eq:dme}
&\Tr_1\!\big[\ee^{-\ii\mathsf{S}\Delta t}(\rho\otimes\sigma)\ee^{\ii\mathsf{S}\Delta t}\big]\nonumber\\
&\quad=\cos^2\!\Delta t\,\sigma+\sin^2\!\Delta t\,\rho-\ii\sin\Delta t\cos\Delta t\,[\rho,\sigma],
\end{align}
where the cross term follows from $\Tr_1[\mathsf{S}(\rho\otimes\sigma)]=\rho\sigma$ and $\Tr_1[(\rho\otimes\sigma)\mathsf{S}]=\sigma\rho$. To first order in $\Delta t$, the right-hand side equals $\sigma-\ii\Delta t[\rho,\sigma]=\ee^{-\ii\rho\Delta t}\sigma\ee^{\ii\rho\Delta t}+\calO(\Delta t^2)$. Thus, each step consumes one copy of $\rho$, which is discarded, and applies to $\sigma$ a short evolution generated by $\rho$. Repeating the step $N$ times with $\Delta t=t/N$ applies $\ee^{-\ii\rho t}$ with error $\calO(t^2/N)$, so that $N=\calO(t^2/\epsilon_{\mathrm{s}})$ copies give a simulation error $\epsilon_{\mathrm{s}}$. This sample complexity is optimal \cite{Kimmel2017}. At the level of registers, the protocol is a collision model in which $\sigma$ undergoes a sequence of short interactions with fresh copies of $\rho$. At the level of qubits, $\mathsf{S}$ is a product of $n$ two-qubit swaps, and $\ee^{-\ii\mathsf{S}\Delta t}$ is not a product of two-qubit gates. It can be implemented with one ancilla qubit and $\calO(n)$ controlled swaps per step.

Quantum phase estimation with controlled-$\ee^{-\ii\rho t}$, applied to $\rho$ itself as the input, produces the state $\sum_j r_j\proj{\chi_j}\otimes\proj{\tilde r_j}$, where $r_j$ and $\ket{\chi_j}$ are the eigenvalues and eigenvectors of $\rho$. Measuring the eigenvalue register samples eigenvectors with probabilities equal to their eigenvalues. Hence, the principal components, that is, the eigenvectors with large eigenvalues, are prepared preferentially and can be probed with further measurements. Resolving eigenvalues to precision $\delta_{\mathrm{r}}$ requires $t=\calO(1/\delta_{\mathrm{r}})$ and hence $\calO(\delta_{\mathrm{r}}^{-2}\epsilon_{\mathrm{s}}^{-1})$ copies, which gives the scaling $\calO(\epsilon^{-3})$ of~\cite{Lloyd2014qPCA} when both errors are set to $\epsilon$. The method is efficient when $\rho$ is approximately low rank, i.e., when a few eigenvalues dominate. If all eigenvalues are of the order of $1/d$, the required evolution time grows linearly with $d$ and the speedup disappears \cite{Lloyd2014qPCA}.

qPCA can be applied to classical and to quantum data. For classical data, let the rows $\bm{a}_i$ of a matrix $A$ be the data vectors. One prepares the normalised state
\begin{equation}\label{eq:qpca_state}
\ket{\Psi_A}=\frac{1}{\lVert A\rVert_{\mathrm{F}}}\sum_i\lVert\bm{a}_i\rVert\,\ket{i}\ket{\bm{a}_i^*},
\end{equation}
where $\ket{\bm{a}_i^*}$ encodes the complex conjugate of the normalised row. Tracing out the index register gives $\rho=A^\dagger A/\Tr(A^\dagger A)$. Without the conjugation, one obtains the transpose, which has the same eigenvalues and complex-conjugated eigenvectors; for real data, the distinction is irrelevant. This $\rho$ is a normalised Gram matrix. It is proportional to the covariance matrix only if the data have been centred beforehand, and its eigenvalues are fractions of the total variance. Preparing $\ket{\Psi_A}$ again requires QRAM-type access. For quantum data, $\rho$ is the state of a physical system, for example a noisy output of a quantum simulator, and qPCA reveals its dominant pure component directly. The application to quantum data is not affected by dequantisation (Sec.~\ref{sec:linalg_deq}) and, together with quantum memory, admits a proven exponential separation in the number of experiments \cite{Huang2022Science} (Sec.~\ref{sec:qdata_memory}). Small-scale hardware realisations of qPCA have used variational circuits on a four-qubit nuclear magnetic resonance (NMR) processor \cite{Xin2021qPCA} and a resonant scheme on a solid-state spin system that distilled the principal component of a $4\times4$ density matrix \cite{Li2021ResonantqPCA}.

\subsection{Dequantisation and its limits}\label{sec:linalg_deq}

The author in~\cite{Tang2019} showed that recommendation systems can be solved classically in time polylogarithmic in the matrix dimensions and polynomial in the rank and the inverse precision, provided that the classical algorithm is given the classical analogue of the quantum state-preparation assumption, namely the ability to sample an index $i$ with probability $\lvert x_i\rvert^2/\lVert\vx\rVert^2$ and to query entries, referred to as $\ell^2$-norm sampling. The same framework dequantises qPCA and nearest-centroid clustering for classical data \cite{Tang2021qPCA} and a broad class of low-rank quantum linear algebra, including regression \cite{Chia2022JACM}. Although the known classical algorithms are slower by large polynomial factors, their existence shows that the exponential speedups were a consequence of the data-access model.

The known dequantisation results do not directly cover matrices that are sparse and full rank without exploitable low-rank structure, as in HHL for well-conditioned sparse systems, or inputs that are quantum, since a classical learner cannot sample from the eigenbasis of an unknown physical state without measuring it. Structured but not low-rank matrices, such as Toeplitz matrices in signal processing, form an intermediate case. Their structure can reduce the gate complexity of Hamiltonian simulation \cite{Laskar2023Toeplitz}, while fast classical structured solvers provide the reference for comparison. Hence, the cases that are not covered by dequantisation mainly concern the QQ setting and fault-tolerant algorithms whose input is generated by another quantum computation, for example, the simulation of a physical system.

\section{Parameterised quantum models}\label{sec:variational}

\subsection{Model definition and control-theoretic interpretation}\label{sec:var_def}

A parameterised quantum circuit (PQC) model, also called a variational model or quantum neural network, has, for a single encoding step, the form of Eq.~\eqref{eq:model} with a trainable unitary $U(\vth)=\prod_k \ee^{-\ii\theta_kG_k/2}F_k$, where the generators $G_k$ are usually Pauli operators and $F_k$ are fixed gates \cite{Mitarai2018,Cerezo2021VQA}. The model is trained by minimising an empirical loss, for example, the mean squared error over $N$ training pairs, with a classical optimiser that queries the quantum device for function values or gradients.

The training of a PQC can be formulated as an optimal control problem, in which the parameters are control amplitudes of a many-body Hamiltonian and the loss is the expectation value of a target observable. Hence, results from quantum control, such as the role of the dynamical Lie algebra generated by the controls, are applicable (Sec.~\ref{sec:var_bp}).

\subsection{Gradient estimation and the parameter-shift rule}\label{sec:var_grad}

Gradients can be estimated on the same hardware as the model output. If a parameter enters through $\ee^{-\ii\theta G/2}$ and $G$ has eigenvalues $\pm1$, Eq.~\eqref{eq:fourier} implies that $f(\theta)$ is a sinusoid of unit frequency, $f(\theta)=a+b\cos\theta+c\sin\theta$, and its derivative is exactly given by
\begin{equation}\label{eq:pshift}
\frac{\partial f}{\partial\theta}=\frac{f(\theta+\pi/2)-f(\theta-\pi/2)}{2},
\end{equation}
which is known as the parameter-shift rule \cite{Mitarai2018,Schuld2019Gradients}. Unlike a finite difference, the rule has no truncation error, so that the estimate from a finite number of shots is unbiased, and the statistical error is not amplified by division by a small step. The rule does not reduce the cost of resolving small gradients. The measured difference equals $2\,\partial f/\partial\theta$ and is exponentially small whenever the gradient is, while the variance of its estimate remains of order $1/N_{\mathrm{s}}$. Equation~\eqref{eq:pshift} applies to a parameter that enters through one gate of the stated form. If a parameter is shared by several gates, the rule is applied to each occurrence separately and the contributions are summed; generalisations exist for generators with more eigenvalues. The cost of a full gradient thus grows linearly with the number $P$ of parameterised gates. This is in contrast to classical backpropagation, whose cost is a constant multiple of one function evaluation; a comparable scaling is not available on quantum hardware in general, because intermediate quantum states cannot be stored and reused without disturbing them.

\subsection{Expressivity and data encoding}\label{sec:var_express}

The expressivity of a model, i.e., the set of functions that it can represent, is determined by the encoding spectrum (Sec.~\ref{sec:data_fourier}) and by the range of Fourier coefficients accessible to the trainable part. Data re-uploading models are universal function approximators in the limit of many layers \cite{PerezSalinas2020,SchuldSweke2021}. Information-geometric measures, such as the effective dimension, have been proposed to quantify the capacity of quantum models \cite{Abbas2021}. High expressivity does not ensure accurate learning, since an excessively expressive model class can exhibit barren plateaus and poor generalisation, as discussed below.

\subsection{Barren plateaus}\label{sec:var_bp}

Authors in~\cite{McClean2018} showed that for PQCs that form approximate 2-designs, the gradient of the loss has zero mean and a variance that decays exponentially in the number of qubits,
\begin{equation}\label{eq:bp}
\E[\partial_k\mathcal{L}]=0,\qquad \Var[\partial_k\mathcal{L}]\in\calO(b^{-n}),\quad b>1 .
\end{equation}
By Chebyshev's inequality, the probability that a gradient component exceeds any fixed threshold is exponentially small, and resolving a typical component requires exponentially many shots (Sec.~\ref{sec:phys_shots}). This phenomenon is referred to as a barren plateau (BP) \cite{Larocca2025BPReview}, and it originates from the concentration of measure in Eq.~\eqref{eq:haar}. A sufficiently random circuit spreads the state over the full Hilbert space, and expectation values of local observables approach their maximally mixed values.

Several sources of BPs have been identified, each under specific assumptions. For layered circuits whose blocks form local 2-designs, global cost functions, such as the fidelity with a given state, show BPs even at shallow depth, whereas local cost functions built from few-body observables have gradients that vanish at most polynomially when the depth is logarithmic in $n$ \cite{Cerezo2021CostBP}. Expressibility, measured by the distance from a 2-design, bounds the gradient variance from above \cite{Holmes2022}, and local Pauli noise suppresses the gradient exponentially in depth (Sec.~\ref{sec:phys_noise}) \cite{Wang2021NIBP}. A Lie-algebraic theory unifies several of these results. For circuits that are deep enough to be approximately uniform on the Lie group generated by the circuit, and when the initial state or the observable belongs to the associated algebra, the variance of the loss is inversely proportional to the dimension of the dynamical Lie algebra $\mathfrak{g}=\mathrm{span}_{\mathrm{Lie}}\{\ii G_k\}$ \cite{Ragone2024Lie,Fontana2024Adjoint}. Under these conditions, a BP occurs when $\dim\mathfrak{g}$ grows exponentially with $n$, as for universal circuits with $\mathfrak{g}=\mathfrak{su}(2^n)$. Beyond BPs, the loss landscapes of PQCs can be dominated by poor local minima even when the gradients do not vanish \cite{AnschuetzKiani2022}.

\subsection{Optimisers and overparameterisation}\label{sec:var_opt}

Three research directions address the training process. The quantum natural gradient preconditions the gradient with the Fubini-Study metric, so that the step size is measured by the change of the quantum state instead of the change of the parameters \cite{Stokes2020QNG}. The estimation of the metric adds circuit evaluations. Overparameterisation theory relates the landscape to the number of parameters. Beyond a threshold that is bounded by the dimension of the dynamical Lie algebra, the quantum Fisher information matrix reaches its maximal rank, and the landscape becomes more favourable \cite{Larocca2023Overparam}. For circuits with an exponentially large algebra, this threshold cannot be reached in practice. For wide random circuits, gradient descent follows linearised dynamics described by a quantum neural tangent kernel, and the residual training error decays exponentially \cite{Liu2023WideQNN}. These results describe trainability, but they do not imply that the trained model is hard to simulate classically, which is the subject of the next subsection.

\subsection{Trainability and classical simulability}\label{sec:var_sim}

The Lie-algebraic results motivate the use of circuits whose dynamical Lie algebra has polynomial dimension, or whose evolution remains in a polynomially sized subspace of operators. However, if the relevant dynamics is confined to a polynomially sized operator subspace, the expectation values can often be computed classically within that subspace, in some cases with the aid of data collected from the quantum device. Authors in~\cite{Cerezo2025Simulability} examined a broad set of architectures and provided evidence that many commonly used BP-free models admit such classical simulation. Quantum convolutional neural networks (QCNNs) constitute a representative case. When randomly initialised, QCNNs act on information carried by low-weight observables, and they are usually benchmarked on datasets that can be classified from those observables. In this regime, their action can be simulated classically with classical shadows, which has been demonstrated for up to 1024 qubits \cite{Bermejo2026QCNN}. Related work constructs classical surrogates of trained quantum models \cite{Schreiber2023Surrogates} and gives conditions under which random Fourier features approximate PQC models \cite{Sweke2025RFF}.

These results do not prove that every trainable PQC is classically simulable. Exceptions may arise from initialisation strategies that start training in an atypical region of the landscape, from models whose relevant subspace is polynomial but whose dynamics within that subspace remains hard to compute, and from heuristic behaviour at scales that have not yet been tested \cite{Cerezo2025Simulability}. Generative models designed to combine trainability with classical hardness have been reported in a preprint \cite{Huang2025Generative} and are discussed in Sec.~\ref{sec:gen_theory}. In general, a proposal for a new PQC model should provide mutually compatible arguments for its trainability and for its classical hardness.

\subsection{Generalisation}\label{sec:var_gen}

Generalisation, i.e., the gap between performance on training data and on unseen data, can be bounded in terms of the number of trainable gates. Authors in~\cite{Caro2022Generalization} proved that for a PQC with $P$ parameterised local gates trained on $N$ samples, the generalisation error scales at worst as $\tilde{\calO}(\sqrt{P/N})$. A refined bound takes the optimisation into account. It has the form $\tilde{\calO}(\sqrt{K/N})+\calO(\sum_{t\notin\mathcal{K}}\Delta_t)$, where $\mathcal{K}$ contains the $K$ gates that change most during training and $\Delta_t$ is the change of gate $t$. Hence, the improvement to $\sqrt{K/N}$ holds only if the remaining changes are small in total. A complementary information-theoretic analysis bounds the generalisation error by the mutual information between the training data and the encoded quantum states \cite{Banchi2021Generalization}. These results are upper bounds for quantum models. They neither compare quantum with classical learners nor establish a quantum advantage in sample efficiency. Uniform bounds of this kind can also be loose. Authors in~\cite{GilFuster2024Rethinking} showed numerically that PQC models can fit random labels, so that bounds that depend only on the model class cannot fully explain the generalisation observed in practice, in line with similar observations for classical deep networks.

\subsection{Symmetry-adapted and structured architectures}\label{sec:var_arch}

Physically motivated architectures restrict the model class by using known structure. QCNNs combine translation-invariant convolutional layers with pooling by measurement and feedforward, in analogy with the renormalisation group and quantum error correction \cite{Cong2019QCNN}. For randomly and independently initialised blocks that form 2-designs, their gradients vanish at most polynomially with $n$ \cite{Pesah2021QCNN}, and they have been used to recognise a symmetry-protected topological phase on a seven-qubit superconducting processor \cite{Herrmann2022QCNN}. Equivariant models build symmetries of the data into the circuit. This construction reduces the effective dimension, can improve trainability and generalisation when the symmetry is present in the learning task, and connects QML with the representation theory of groups \cite{Larocca2022GroupInvariant,Meyer2023Symmetry,Nguyen2024Equivariant}. However, the structure that improves trainability also tends to facilitate classical simulation (Sec.~\ref{sec:var_sim}). Quantum versions of the attention layers of classical transformers have also been proposed, and small instances have been run on up to six superconducting qubits \cite{Cherrat2024QViT}. For all these architectures, the design problem is to find structure that matches the data without reducing the model to a classically tractable subspace.

\subsection{Quantum reinforcement learning}\label{sec:var_rl}

In reinforcement learning, an agent learns a policy by interacting with an environment and receiving rewards. Two quantum formulations have been studied. In the first, the environment can be queried coherently, in superposition over action sequences. In this case, amplitude amplification finds rewarded sequences quadratically faster and reduces the number of interactions needed for learning \cite{DunjkoTaylorBriegel2016}. This mechanism was demonstrated with an integrated photonic processor in which the agent and the environment exchanged single photons, which reduced the learning time of the agent \cite{Saggio2021RL}. In the second formulation, a PQC serves as the policy of an agent in a classical environment. Separations have been proven for environments constructed from cryptographic hardness \cite{Jerbi2021Policies}, while the performance on standard benchmark environments remains to be established.

\section{Quantum kernel methods}\label{sec:kernels}

\subsection{Kernels as state overlaps}\label{sec:kern_def}

Kernel methods are well established in classical ML \cite{ScholkopfSmola2002}. A kernel $k(\vx,\vx')=\langle\phi(\vx),\phi(\vx')\rangle$ is an inner product of feature vectors. By the representer theorem, the minimiser of an empirical loss with a regulariser that increases with the norm of $f$ in the feature space has the form $f(\vx)=\sum_{i=1}^N\alpha_i k(\vx_i,\vx)$. The coefficients follow from a convex optimisation problem if, in addition, the loss is convex in the predictions and the regulariser is convex, as for the squared norm. A quantum computer can evaluate a kernel by using density operators as feature vectors. For pure encoded states \cite{Havlicek2019,SchuldKilloran2019},
\begin{equation}\label{eq:qkernel}
k(\vx,\vx')=\Tr\!\big[\rho(\vx)\rho(\vx')\big]=\big\lvert\braket{\psi(\vx)}{\psi(\vx')}\big\rvert^2 ,
\end{equation}
which is the transition probability, or fidelity, between two encoded states. For mixed states, for example in the presence of noise, the Hilbert-Schmidt overlap $\Tr[\rho(\vx)\rho(\vx')]$ generally differs from the fidelity. The pure-state kernel is measured by preparing $V(\vx')^\dagger V(\vx)\ket{0}$ and recording the probability of returning to $\ket{0}$, referred to as the compute-uncompute test, or with a swap test on two registers. Both procedures quantify, through interference, the overlap of two data-dependent evolutions.

Because of the linearity of Eq.~\eqref{eq:model}, every PQC model with a single fixed encoding step is a linear model in the feature space of density operators. Hence, the kernel model obtained from Eq.~\eqref{eq:qkernel} reaches a regularised training loss at least as low as that of any such model with the same encoding and the same regularisation \cite{Jerbi2023BeyondKernels}. This guarantee comes at a computational cost, since a kernel model requires $\calO(N^2)$ kernel evaluations, whereas a PQC is trained by gradient descent. Models with data re-uploading are not limited to kernels with a fixed encoding \cite{Jerbi2023BeyondKernels}.

\subsection{Early experimental realisations}\label{sec:kern_exp}

Authors in~\cite{Havlicek2019} implemented a quantum kernel estimator and a variational classifier with the IQP-type feature map of Sec.~\ref{sec:data_encoding} on two superconducting qubits, for a synthetic dataset constructed such that the labels depend on the feature map. Authors in~\cite{Peters2021Kernels} classified 67-dimensional cosmological data with a 17-qubit kernel on a superconducting processor. They chose a circuit ansatz that keeps the kernel magnitudes from vanishing and applied error mitigation tailored to kernel estimation, and the test accuracy was comparable to noiseless simulation and to classical methods.

\subsection{Inductive bias and the role of data}\label{sec:kern_bias}

A large feature space does not ensure generalisation. A kernel whose off-diagonal values are all close to zero treats every pair of points as unrelated, and such a model cannot generalise from fewer training points than the dimension of its feature space \cite{Kubler2021}. The decisive property is the inductive bias, i.e., whether the notion of similarity defined by the kernel matches the structure of the target function.

Authors in~\cite{Huang2021PowerData} formalised this statement. For a kernel with an invertible Gram matrix $K$, normalised to $\Tr K=N$, the expected prediction error after training on $N$ points is bounded by $\calO(\sqrt{s_K/N})$, where $s_K=\bm{y}^{\mathsf{T}}K^{-1}\bm{y}$ measures the complexity of the labels $\bm{y}$ with respect to the kernel. To compare a quantum kernel $K^Q$ with a classical kernel $K^C$, they defined the \emph{geometric difference}
\begin{equation}\label{eq:geomdiff}
g_{CQ}=\sqrt{\big\lVert\sqrt{K^Q}\,(K^C)^{-1}\sqrt{K^Q}\big\rVert_\infty},
\end{equation}
where $\lVert\cdot\rVert_\infty$ is the spectral norm; for nearly singular matrices, $K^C$ is replaced by a regularised matrix. The geometric difference relates the two model complexities, $s_{K^C}\le g_{CQ}^2\,s_{K^Q}$ for all labels. This relation concerns error bounds and does not order the actual test errors of the two models. If $g_{CQ}$ is small, the classical kernel has a guarantee close to that of the quantum kernel for every labelling, regardless of the computational hardness of the quantum kernel. A potential separation requires $g_{CQ}$ of the order of $\sqrt{N}$ and labels for which $s_{K^Q}$ is small while $s_{K^C}$ is large.

Both quantities are needed to assess fidelity kernels in large Hilbert spaces, whose Gram matrix approaches the identity. In this limit, $s_{K^Q}\to\bm{y}^{\mathsf{T}}\bm{y}=N$ for labels $\pm1$, and the bound for the quantum model becomes vacuous. The value of $g_{CQ}$ depends on the classical kernel. It approaches one for a classical kernel that is also close to the identity, such as a Gaussian kernel of small width, and it can be large for a smooth kernel with small eigenvalues, without any benefit for prediction. Authors in~\cite{Huang2021PowerData} found small geometric differences for existing fidelity kernels and attributed them to encoded inputs that are widely separated in the Hilbert space. Hence, they proposed projected quantum kernels, $k^{\mathrm{PQ}}(\vx,\vx')=\exp\!\big[-\gamma\sum_j\lVert\rho_j(\vx)-\rho_j(\vx')\rVert_F^2\big]$, built from reduced single-qubit density matrices $\rho_j$, and observed larger geometric differences on engineered datasets with up to 30 qubits in simulation.

\subsection{Exponential concentration and kernel bandwidth}\label{sec:kern_conc}

Concentration of measure affects kernel values as well as gradients. Authors in~\cite{Thanasilp2024Concentration} identified four sources of exponential concentration of kernel values, namely expressive embeddings, global measurements, entanglement, and noise, and derived a bound for each. When the off-diagonal kernel values concentrate around $\calO(2^{-n})$, estimating them with relative precision requires exponentially many shots. Hence, with a polynomial shot budget, the estimated Gram matrix is, with high probability, statistically indistinguishable from one that carries no information about the data. This is the kernel analogue of a barren plateau.

Concentration can be mitigated by reducing the effective rotation angles through a rescaling of the data, $\vx\mapsto c\,\vx$ with $c<1$, where $c$ is referred to as the kernel bandwidth \cite{ShaydulinWild2022}. A small bandwidth keeps the encoded states close to one another and restores a useful inductive bias. However, it also moves the kernel towards a regime in which it is well approximated by low-order polynomial or Gaussian kernels, which again raises the question of classical simulability. Kernels can also be trained by maximising their alignment with the labels \cite{Glick2024Covariant}, although trained embeddings can themselves concentrate \cite{Thanasilp2024Concentration}.

\subsection{Provable separations and group-structured data}\label{sec:kern_sep}

Authors in~\cite{LiuArunachalamTemme2021} constructed a classification problem for which a quantum kernel method learns efficiently, while no efficient classical learner can achieve an accuracy noticeably better than random guessing, under the assumption that the discrete logarithm problem is classically hard. The data are integers $x\in\mathbb{Z}_p^*$, labelled according to whether $\log_g x$ lies in a hidden interval. The quantum feature map uses Shor's algorithm to map the data to states in which the labels become linearly separable. This construction establishes a rigorous separation for quantum kernel methods, although the task is artificial and the feature map requires fault-tolerant hardware.

Authors in~\cite{Glick2024Covariant} generalised this idea to data with group structure. For a group $G$ with a unitary representation $D(g)$ and a fiducial state $\ket{\psi}$, the covariant kernel $k(g,g')=\lvert\bra{\psi}D(g)^\dagger D(g')\ket{\psi}\rvert^2$ depends on the data only through the group, and the fiducial state can be optimised by kernel alignment. The method was demonstrated with 27 superconducting qubits on a learning problem. A subsequent study with up to 156 qubits addressed two types of data, each with three classes \cite{Agliardi2025Kernels}. The two settings differ in the data and in the training procedure, and in both cases the accuracy without error mitigation at large qubit numbers is close to that of random guessing. Further runs and larger test sets would allow a more detailed comparison between quantum and classical kernels.

\subsection{Summary of evidence}\label{sec:kern_status}

The theoretical properties of quantum kernels have been studied extensively. Conditional separations are proven for structured, cryptographically motivated tasks. Generic fidelity kernels on unstructured classical data concentrate under the conditions of Sec.~\ref{sec:kern_conc}. In simulations, such kernels are often matched by classical kernels. Hardware experiments have reached more than one hundred qubits without an established advantage over classical baselines. A systematic numerical benchmark of twelve QML models on 160 classical datasets, reported in a preprint, found that standard classical models systematically outperformed the quantum classifiers, and that removing entanglement often did not reduce, and sometimes improved, the performance of the quantum models \cite{Bowles2024Benchmark}. A direction for further research is the identification of data whose structure, for example a group, a physical symmetry, or a quantum origin, matches the operations that a quantum feature map implements efficiently.

\section{Quantum reservoir computing and extreme learning machines}\label{sec:reservoir}

\subsection{Physical reservoir computing with quantum systems}\label{sec:res_intro}

Reservoir computing uses the natural dynamics of a physical system as a fixed nonlinear feature generator and trains only a linear readout \cite{JaegerHaas2004}. An input sequence $u_1,u_2,\dots$ drives the reservoir, and a linear combination of observed reservoir variables predicts the target. Training reduces to a linear regression, which is a convex problem of low computational cost. The approach is well suited to time series such as speech, sensor signals, and channel equalisation in communications. An effective reservoir requires a rich, high-dimensional response and fading memory, i.e., its response depends on recent inputs and forgets the distant past.

In quantum reservoir computing (QRC), the reservoir is a quantum many-body system \cite{FujiiNakajima2017}. Each input is injected, for example by resetting or rotating one qubit, after which the system evolves under its Hamiltonian. Hence, the state follows a sequence of input-dependent channels,
\begin{equation}\label{eq:qrc}
\rho_k=\mathcal{T}_{u_k}(\rho_{k-1}),\qquad y_k=\sum_i w_i\Tr(O_i\rho_k)+w_0 .
\end{equation}
The features are expectation values of a set of observables $O_i$, and the weights $w_i$ are obtained by ridge regression.

Three related notions of memory loss are distinguished. A reservoir has the \emph{echo-state property} if, after a long input sequence, its state is determined by the inputs and no longer depends on the initial state. It has \emph{fading memory} if its output depends continuously on the past inputs with a weight that decreases for inputs further in the past. \emph{One-step contractivity} means that $D(\mathcal{T}_u\rho,\mathcal{T}_u\sigma)\le r\,D(\rho,\sigma)$ for all states and inputs, with $r<1$ and a distance $D$ such as the trace distance. It is sufficient for the echo-state property but not necessary, since contraction over several steps also suffices. If all maps $\mathcal{T}_u$ are unitary, the distance between two initial states is conserved, and the echo-state property is absent. Injecting the input by resetting or replacing a qubit makes $\mathcal{T}_u$ non-unitary and provides the required dissipation, whereas injection by a unitary rotation does not. Hence, dissipation, which is usually undesirable in quantum computing, is a design resource in QRC.

The readout introduces an additional cost. The number of available features grows exponentially with $n$ in principle, since there are $4^n-1$ nonidentity Pauli observables. However, each feature is estimated from shots, and in strongly scrambling reservoirs, the features concentrate (Sec.~\ref{sec:phys_conc}). In addition, a projective measurement at time $k$ disturbs the state that carries the memory. One option is to replay the input history, or a window that covers the memory time, for every output time and every shot, which multiplies the execution time by the length of the window. A second option is to use weak or ancilla-based mid-circuit measurements, which trade the information gained per run against back-action on the reservoir. Consequently, the useful dimension of the feature space is limited by the shot budget, the measurement scheme, and the dynamical regime of the reservoir.

\subsection{Quantum extreme learning machines}\label{sec:res_qelm}

A quantum extreme learning machine (QELM) is a reservoir without memory. Each input is encoded into $\rho(\vx)$, a fixed channel acts on it, and a fixed set of measurements produces the features. By Eq.~\eqref{eq:model}, the output is $\sum_i w_i\Tr[E_i\rho(\vx)]$ for effective measurement operators $E_i$. Hence, a QELM with a single encoding step is a linear model on the encoded state, and its expressivity is limited by the encoding \cite{Innocenti2023QELM}. The role of the reservoir is to select which linear functionals of $\rho(\vx)$ are accessible with the available measurements. The QELM is thus a physical realisation of the linear model discussed in Sec.~\ref{sec:phys_born}.

\subsection{Experimental realisations}\label{sec:res_exp}

Since reservoir methods avoid gradient-based training of the quantum device, they have been implemented on comparatively large devices. In the preprint~\cite{Kornjaca2024QRC}, the authors implemented a gradient-free QRC algorithm on a neutral-atom analogue processor with Rydberg interactions, using up to 108 atoms for binary and multiclass image classification and time-series prediction. They reported performance competitive with classical baselines that improved with system size, and on synthetic datasets constructed from the geometric difference of Eq.~\eqref{eq:geomdiff}, the quantum features performed better than the classical kernels tested. Authors in~\cite{Senanian2024Microwave} used a superconducting oscillator coupled to a qubit as an analogue quantum reservoir that processes microwave signals directly, without digitisation, and classified several signal types with high accuracy at very low signal power. The authors note that their work does not address computational separations. However, the experiment indicates that sensing and processing can be combined in one device, where a quantum system acts on signals before they become classical data.

Shallow entangled circuits have also been studied for time-series prediction on superconducting processors \cite{Laskar2025QTS}. In this approach, temporal windows are encoded into single-qubit rotations, and sparse entangling layers introduce correlations between the time steps, with a circuit depth and a two-qubit gate count that grow linearly with the number of qubits. The objective is to examine the role of entanglement in prediction tasks under the depth constraints of current hardware. Since the input window is supplied classically, the temporal information enters through the encoding, in contrast to a reservoir with an internal quantum memory.

QRC is closely related to established methods in communication engineering and signal processing. Its tasks, such as equalisation, prediction, and signal classification, and its training procedure, namely linear regression on reservoir states, coincide with those of classical reservoir computing. Whether quantum dynamics provides features that are useful, hard to emulate classically, and robust to shot noise remains an open question.

\section{Quantum generative models}\label{sec:generative}

A quantum state defines a probability distribution through the Born rule. A quantum circuit Born machine, hereafter Born machine, is a PQC whose measurement statistics in the computational basis form the model distribution \cite{Benedetti2019Generative,LiuWang2018},
\begin{equation}\label{eq:born_machine}
p_{\vth}(\bm{b})=\big\lvert\bra{\bm{b}}U(\vth)\ket{0^n}\big\rvert^2,\qquad \bm{b}\in\{0,1\}^n .
\end{equation}
Each measurement shot on a quantum device yields one sample from this distribution. In contrast, evaluating $p_{\vth}(\bm{b})$ for a given $\bm{b}$ is generally hard. Hence, Born machines are implicit generative models and are trained with sample-based losses such as the maximum mean discrepancy, whose gradients can be estimated with parameter shifts \cite{LiuWang2018}. In the absence of noise, sampling from some circuit families, including IQP circuits and random circuits, is believed to be classically intractable \cite{BremnerMontanaroShepherd2016,Arute2019}. This property motivates Born machines as candidate models for distributions that are hard to sample classically.

\subsection{Learnability and expressivity separations}\label{sec:gen_theory}

Classical hardness of sampling does not imply learnability. A generative model is required, in addition, to be trainable from data and to possess an inductive bias that matches the target distribution. Superpolynomial separations for density modelling have been proven under cryptographic assumptions \cite{Pirnay2023Density}, and expressivity separations between classical Bayesian networks and models with quantum correlations follow from quantum contextuality \cite{Gao2022Correlations}. In the recent preprint~\cite{Huang2025Generative}, the authors introduced families of generative quantum models that are reported to be hard to simulate classically, efficiently trainable, and free of barren plateaus. Experiments on a superconducting processor with 68 qubits addressed the learning of classically intractable distributions and of quantum circuits for physical simulation. Whether trainability and classical hardness can coexist for data of practical relevance remains an open question.

Other generative architectures include quantum generative adversarial networks, in which the generator and the discriminator may be quantum \cite{LloydWeedbrook2018}, and quantum Boltzmann machines, which use the Gibbs state of a transverse-field Ising Hamiltonian as the model \cite{Amin2018QBM}. Preparing Gibbs states of non-commuting Hamiltonians is a hard problem, and quantum Boltzmann machines are regarded as candidates for fault-tolerant hardware. Quantum denoising diffusion models divide the generation of an ensemble of quantum states into a sequence of shallow denoising steps, each trained on an intermediate task in order to avoid BPs \cite{Zhang2024QuDDPM}. The original proposal was evaluated in numerical simulations.

\subsection{Experimental realisations and hybrid pipelines}\label{sec:gen_exp}

Early experiments trained Born machines on four trapped-ion qubits to reproduce the bars-and-stripes dataset and studied the interplay of hardware noise and the classical optimiser \cite{Zhu2019Training}. Authors in~\cite{Rudolph2022Digits} used an eight-qubit Born machine on a trapped-ion processor as the prior of a classical adversarial network that generated handwritten digits. With measurements in several bases, the hybrid model reached a slightly higher quality score than a classical adversarial network with a 16-bit random prior.

In the life sciences, the authors in~\cite{GhaziVakili2025KRAS} combined a 16-qubit Born machine, executed on superconducting hardware, with a classical long short-term memory network as a hybrid generator of candidate inhibitors of the cancer-related protein KRAS. Fifteen molecules were synthesised and tested experimentally, and two were identified as promising candidates for further development. The study provides an example of a QML workflow with experimental validation in drug discovery. The authors' comparisons with classical generative models suggest that the quantum prior improved distribution learning at the scale studied. Because the pipeline also contains substantial classical components, including virtual screening, filtering, and the recurrent network, independent ablation studies against well-tuned classical priors are required to establish the contribution of the quantum component.

\section{Learning from quantum data}\label{sec:qdata}

For quantum data, learning theory is closely linked to the theory of measurement. The relevant quantities are the number of copies of a state, or of runs of an experiment, that are needed to predict its properties, and the reduction obtained by storing copies in a quantum memory and measuring them jointly. Proven separations with experimental support are available in this setting.

\subsection{Quantum learning theory}\label{sec:qdata_theory}

In the probably-approximately-correct (PAC) framework, a learner receives labelled examples drawn from an unknown distribution and outputs, with probability at least $1-\delta$, a hypothesis with error at most $\epsilon$ \cite{Valiant1984}. Quantum versions replace classical examples by quantum examples $\sum_x\sqrt{D(x)}\ket{x}\ket{f(x)}$. For distribution-free PAC learning, quantum examples reduce the sample complexity by at most a constant factor \cite{ArunachalamDeWolf2018}. Under specific distributions, the reduction can be substantial; for example, disjunctive normal form formulas are efficiently learnable from quantum examples under the uniform distribution by Fourier sampling \cite{BshoutyJackson1999}. Computational separations for classical data are discussed in Sec.~\ref{sec:data_settings}.

For quantum data, the relevant resource is the number of copies or experiments. Learning a full $d$-dimensional state to trace distance $\epsilon$ requires $\Theta(d^2/\epsilon^2)$ copies, up to logarithmic factors, when copies can be measured jointly \cite{Haah2017}. This number is exponential in $n$. Consequently, full tomography is infeasible beyond small systems, and practical protocols estimate specific properties.

\subsection{Classical shadows and randomised measurements}\label{sec:qdata_shadows}

Classical shadows enable the prediction of many properties of a state from few measurements \cite{HuangKuengPreskill2020,Elben2023Toolbox}. In each run, a random unitary $U$ from a fixed ensemble is applied and all qubits are measured in the computational basis, giving an outcome $\ket{\bm{b}}$. Since the measurement channel $\mathcal{M}(\rho)=\E_U\sum_{\bm{b}}\bra{\bm{b}}U\rho U^\dagger\ket{\bm{b}}\,U^\dagger\proj{\bm{b}}U$ is invertible for tomographically complete ensembles, the operator $\hat\rho=\mathcal{M}^{-1}(U^\dagger\proj{\bm{b}}U)$ is an unbiased estimator of $\rho$, referred to as a snapshot. For random single-qubit Pauli measurements, the snapshot factorises as
\begin{equation}\label{eq:shadow}
\hat\rho=\bigotimes_{j=1}^n\big(3\,U_j^\dagger\proj{b_j}U_j-I\big).
\end{equation}
Averaging $\Tr(O_i\hat\rho)$ over $N$ snapshots with a median-of-means estimator predicts $M$ observables $O_1,\dots,O_M$ to accuracy $\epsilon$ with
\begin{equation}\label{eq:shadow_N}
N=\calO\!\Big(\frac{\log M}{\epsilon^2}\max_i\lVert O_i\rVert_{\mathrm{shadow}}^2\Big)
\end{equation}
snapshots, where the squared shadow norm equals $3^k$ for Pauli observables of weight $k$ with Pauli measurements and is at most $3\Tr(O^2)$ for global Clifford measurements \cite{HuangKuengPreskill2020}. Owing to the logarithmic dependence on $M$, exponentially many few-body properties can be predicted from polynomially many runs. Randomised measurements have been implemented on several experimental platforms \cite{Elben2023Toolbox}.

Classical shadows also provide training data for classical ML from quantum experiments. Authors in~\cite{Huang2022ScienceML} proved that a classical learner trained on shadow data from ground states of a family of gapped local Hamiltonians can predict ground-state properties of new Hamiltonians in the same phase, whereas classical algorithms that do not learn from data cannot achieve this efficiently for some problems unless widely believed complexity conjectures fail. In this QC setting, quantum devices generate the data, and classical learning extracts the predictions.

\subsection{Quantum memory and exponential separations}\label{sec:qdata_memory}

A learner with quantum memory can store several copies of a state and measure them jointly, which can be exponentially more efficient than measuring each copy separately. Pauli observables constitute a representative case. For two copies of an $n$-qubit state, the operators $P\otimes P$ for all Pauli strings $P$ commute with one another, because two Pauli strings either commute or anticommute and the two signs cancel in the tensor product. Hence, they are simultaneously diagonal in the basis formed by products of two-qubit Bell states between corresponding qubits of the two copies. Each Bell-basis measurement on $\rho\otimes\rho$ thus gives an unbiased estimate of $\Tr[(P\otimes P)(\rho\otimes\rho)]=\Tr(P\rho)^2$ for all $4^n$ Pauli strings simultaneously. This stage uses $2n$ qubits and one layer of two-qubit gates. It yields the magnitudes $\lvert\Tr(P\rho)\rvert$ but not the signs. In a second stage, the signs of the strings with non-negligible magnitude are obtained from collective measurements on further copies that are held in the quantum memory at the same time and are only weakly disturbed, which imposes stronger requirements on the hardware. In total, all $4^n$ Pauli expectation values are predicted to accuracy $\epsilon$ from $\calO(n/\epsilon^4)$ copies, whereas any learner that measures copies one at a time, even adaptively, requires $2^{\Omega(n)}$ copies for this task \cite{HuangKuengPreskill2021PRL,ChenCotlerHuangLi2021}.

Authors in~\cite{Huang2022Science} proved such separations for predicting properties of states, for qPCA on noisy states, and for learning approximate models of physical dynamics, and implemented the corresponding protocols on a superconducting processor with 40 qubits, comprising 20 system and 20 memory qubits, and up to approximately 1300 gates. With quantum-enhanced experiments, the learner reached the target accuracy with few runs, whereas a conventional strategy based on randomised single-copy measurements remained close to random guessing for ten or more system qubits within 5000 runs. In addition, an unsupervised learner separated time-reversal-symmetric from general dynamics, which the conventional data could not. The experiment is subject to several limitations. The quantum data were prepared on the processor itself, without an external sensor, and the conventional baseline used randomised Pauli measurements in place of the theoretically optimal single-copy strategy. The qPCA separation was not tested experimentally. Moreover, the separation concerns the number of experiments and makes no statement about the computational running time. The finite-size data support the theory, but they cannot verify an asymptotic lower bound or exclude every admissible conventional strategy. Such statements follow only from the theorems, which hold for specified task families and access models. Within these limits, the experiment constitutes a hardware demonstration of a learning protocol with a proven exponential separation. The speedups of Sec.~\ref{sec:linalg} compare quantum and classical computers on classical inputs, whereas this separation compares learners with and without coherent quantum memory.

Such separations belong to a broader family of unconditional separations in information resources, one of which has been demonstrated on a trapped-ion processor for a complement-sampling task with up to 55 qubits \cite{Benedetti2025Complement}. Although this experiment does not address a learning task on practical data, it shows that information-theoretic separations, which do not rely on unproven complexity assumptions, can be tested on current hardware.

\subsection{Hamiltonian and process learning}\label{sec:qdata_hamiltonian}

Hamiltonian learning aims to estimate the parameters $\theta_a$ of a Hamiltonian $H=\sum_a\theta_aP_a$ from experiments on the system. It is the quantum counterpart of system identification in control engineering, and it underlies the calibration of quantum devices, the characterisation of materials, and NMR spectroscopy. The achievable precision depends on the coherence of the probing protocol. Estimating a single frequency from $N$ independent measurements at a fixed evolution time gives an error $\propto N^{-1/2}$, while coherent strategies with total evolution time $T$ reach the Heisenberg scaling $\propto T^{-1}$. Authors in~\cite{HuangTongFangSu2023} showed that Heisenberg-limited learning of many-body Hamiltonians with local interactions is possible, with total evolution time $\calO(\epsilon^{-1})$. Geometrically local Hamiltonians can also be learned from thermal Gibbs states at any fixed temperature with a number of copies that grows polynomially with the system size \cite{Anshu2021Sample}. At high temperature, a later algorithm needs a number of copies that grows only logarithmically with the system size \cite{Haah2024Gibbs}.

Quantum resources can also be used within the learner. In quantum Hamiltonian learning, a trusted quantum simulator evaluates the likelihoods required for Bayesian inference, which can be hard to compute classically \cite{Wiebe2014QHL}. This protocol was demonstrated by learning the electron-spin Hamiltonian of a nitrogen-vacancy centre with a silicon-photonic quantum simulator, with a parameter uncertainty of approximately $10^{-5}$ \cite{Wang2017QHL}. More recently, second-order out-of-time-order correlators (OTOCs) were measured on a superconducting processor with 103 operational qubits \cite{GoogleQAI2025Echoes}. Three system sizes were considered. The correlators reported to be beyond the capacity of known classical algorithms used 65 qubits, and comparisons with exact simulation extended to 40 qubits. The Hamiltonian-learning example used a 34-qubit geometry and estimated a single parameter, with classically simulated data in place of a measured physical system.

\subsection{Learning with entangled sensor networks}\label{sec:qdata_sensing}

Quantum sensing is a source of quantum data, and learning tasks can be formulated directly at the physical layer. In supervised learning assisted by an entangled sensor network, a variational circuit tunes the multipartite entanglement shared by several sensors and the measurement settings, so that the network classifies the sensed signal directly, without estimating each parameter separately \cite{ZhuangZhang2019}. Entanglement reduces the error probability of such classification tasks below what separable sensors achieve with the same resources. Authors in~\cite{Xia2021SLAEN} demonstrated this with an optical entangled sensor network that classified multidimensional radio-frequency signals, and observed an entanglement-enabled reduction of the error probability. Together with analogue quantum reservoirs that process microwave signals directly \cite{Senanian2024Microwave}, these experiments represent a form of QML in which the learner acts on weak physical signals before they are converted into classical information, and the benefit of quantum resources is quantified by physical figures of merit.

\section{Machine learning for quantum technologies}\label{sec:ml4q}

The reverse direction, i.e., the use of classical ML to build, operate, and understand quantum systems, is a comparatively mature part of the field \cite{Carleo2019RMP,Alexeev2025AI4QC}. A brief summary is given here, since these methods often affect the outcome of quantum learning experiments.

For the representation and reconstruction of quantum states, neural-network quantum states describe many-body wave functions variationally \cite{CarleoTroyer2017}, and neural networks reconstruct states from measurement data \cite{Carleo2019RMP}. ML also classifies phases of matter from sampled configurations of many-body systems \cite{CarrasquillaMelko2017}.

In quantum error correction, decoding, i.e., inferring the most likely error from syndrome measurements, has to be fast and accurate. A recurrent, transformer-based decoder trained on simulated and experimental data achieved high accuracy on surface-code memory experiments from a superconducting processor, and it maintained this performance on simulated data with leakage and crosstalk by using soft readout information \cite{Bausch2024AlphaQubit}.

In control, calibration, and compilation, reinforcement learning has been used to discover quantum control protocols and error-correction strategies, and ML methods are used to calibrate devices and to synthesise and route circuits during compilation \cite{Alexeev2025AI4QC}.

In quantum-centric supercomputing workflows such as sample-based quantum diagonalisation, a quantum processor samples electronic configurations and a classical computer diagonalises the Hamiltonian in the sampled subspace. Physics-informed generative ML models have been used to recover and extend the configurations sampled from noisy hardware, producing compact subspaces that reduce the diagonalisation cost while maintaining accuracy on superconducting processors \cite{Patra2026QCSC}.

These methods are applied to present devices, and their importance is expected to increase with system size. They also affect QML experiments, since decoding, calibration, and compilation determine the noise level and thus the signal that is available to a learning circuit.

\section{Experimental implementation and benchmarking}\label{sec:hardware}

\subsection{Hardware platforms}\label{sec:hw_platforms}

QML experiments have been performed on various hardware platforms, and each platform has distinct strengths for learning tasks. Superconducting circuits provide fast gates, lithographic fabrication, and processors with more than one hundred qubits connected by tunable couplers, together with mid-circuit measurement and feedforward; they have been used for digital QML experiments with one hundred qubits or more \cite{Agliardi2025Kernels,Laskar2025QTS}. Superconducting bosonic modes can also act directly as analogue processors for microwave signals \cite{Senanian2024Microwave}. Trapped ions provide long coherence times, high-fidelity gates, and all-to-all connectivity, which simplify the circuits needed for generative models and for information-theoretic separation experiments \cite{Zhu2019Training,Rudolph2022Digits,Benedetti2025Complement}. Neutral atoms in optical tweezers provide large, reconfigurable arrays and native many-body Rydberg dynamics that serve directly as quantum reservoirs \cite{Kornjaca2024QRC}. Photonic systems interface directly with communication links and sensor networks and have been used for Hamiltonian learning, reinforcement learning, and entangled-sensor classification \cite{Wang2017QHL,Saggio2021RL,Xia2021SLAEN}, although many single-photon detectors require cryogenic operation. Nuclear and electron spins offer precise control in small registers and are suitable platforms for sensing and spectroscopy \cite{Xin2021qPCA,Li2021ResonantqPCA}. Since the platforms differ in native operations, connectivity, and timescales, co-design of the learning model and the hardware is advantageous, for example by using the native dynamics as a reservoir or the native symmetries as an inductive bias.

\subsection{Measurement budgets}\label{sec:hw_shots}

The dominant cost of near-term QML is usually the number of circuit executions. Estimating a loss to precision $\epsilon$ requires $\calO(\epsilon^{-2})$ shots [Eq.~\eqref{eq:shots}]; a gradient over $P$ parameters multiplies this by $\calO(P)$; and a kernel matrix over $N$ training points requires $\calO(N^2)$ entries, each estimated from shots. Classical shadows and grouping of commuting measurements reduce the number of measurement settings when many observables are needed. The projected kernels of Sec.~\ref{sec:kern_bias} are primarily intended to mitigate concentration. Since the reduced density matrices are measured once per data point, the number of quantum measurement settings scales with $N$, while the $\calO(N^2)$ kernel entries are still evaluated classically from these data. In all these cases, the total shot budget should be reported together with the accuracy.

\subsection{Error mitigation and the utility regime}\label{sec:hw_mitigation}

Error mitigation estimates noiseless expectation values from noisy circuits without full error correction \cite{Cai2023RMP}. Zero-noise extrapolation measures an observable at several amplified noise levels and extrapolates to zero noise \cite{Temme2017}. It cancels the leading terms of the bias under an assumed dependence of the expectation value on the noise strength. A residual bias remains from higher-order terms, from imperfect noise amplification, and from the choice of the extrapolation function. Probabilistic error cancellation represents the inverse of the noise channel as a quasi-probability mixture of implementable operations. It is unbiased if the noise model is known exactly and stable in time, and errors of the model reappear as bias. Both methods increase the variance. For probabilistic error cancellation, the sampling overhead grows as $\gamma^{2}$, where $\gamma\ge1$ is the one-norm of the quasi-probability distribution, which itself grows exponentially with the number of noisy gates. Lower bounds have been derived for specified noise models, such as local depolarising noise in every layer. For broad classes of protocols, the sampling cost grows exponentially with depth \cite{Takagi2022Limits}, and in the worst case it is superpolynomial in $n$ already at very low depth \cite{Quek2024Limits}.

Within these limits, mitigated experiments have reached the utility regime. Authors in~\cite{Kim2023Utility} measured expectation values of a kicked Ising model on 127 superconducting qubits with circuits of up to 60 layers of two-qubit gates, beyond brute-force classical simulation, and benchmarked them against approximate classical methods. Subsequent tensor-network and Pauli-propagation simulations reproduced the reported values at moderate classical cost \cite{Tindall2024,Begusic2024}. These studies illustrate the definition of utility in Table~\ref{tab:terms}, since quantum and classical methods produced consistent results for a problem at a scale that requires either a quantum processor or sophisticated classical approximations. They also show that QML claims at the utility scale should be accompanied by the best available classical simulations of the same circuits.

\subsection{Benchmarking methodology}\label{sec:hw_bench}

Because most QML results on classical data are empirical, the benchmarking methodology determines the conclusions that can be drawn. Authors in~\cite{Bowles2024Benchmark} observed that a large fraction of recent QML papers reported outperforming classical models. In a systematic numerical study with a hyperparameter search for all models, they showed that standard classical models usually performed better on the same tasks. Authors in~\cite{SchuldKilloran2022} argued that the focus of the field should extend from outperforming classical methods to understanding the inductive bias of quantum models. Table~\ref{tab:checklist} summarises these recommendations as a checklist for authors, reviewers, and readers, and Table~\ref{tab:experiments} lists selected hardware experiments together with the comparisons they reported.

The checklist can be applied to the experiments discussed in this review. For example, the 156-qubit kernel experiment reports a classical kernel baseline (item~3) and the effect of error mitigation (item~6), and it is based on a single run (item~7) \cite{Agliardi2025Kernels}. Additional baselines that are suited to small datasets, such as Gaussian processes and gradient-boosted trees, would support further conclusions on the small-data regime.

\begin{table}[t]
\centering
\caption{Checklist for evaluating a QML performance claim}
\label{tab:checklist}
\begin{tabular}{@{}p{8.80cm}@{}}
\toprule
\rr 1.~Data access: Method of data loading, with its cost included in the comparison.\\
\addlinespace[2pt]
\rr 2.~Readout: Measured observables and total shot budget.\\
\addlinespace[2pt]
\rr 3.~Baselines: Classical models of several families tuned with equal effort, including kernels, gradient-boosted trees, neural networks, and tensor networks.\\
\addlinespace[2pt]
\rr 4.~Simulability: Analysis of classical simulability in terms of low-weight subspaces, entanglement, dynamical Lie algebra, and noise strength, and comparison with a classical surrogate.\\
\addlinespace[2pt]
\rr 5.~Scaling: Scope of the claim, i.e., single instance or scaling with problem size, and analysis of concentration and barren plateaus.\\
\addlinespace[2pt]
\rr 6.~Noise: Effect and sampling overhead of error mitigation.\\
\addlinespace[2pt]
\rr 7.~Statistics: Averages over datasets, splits, and random seeds, with uncertainties.\\
\addlinespace[2pt]
\rr 8.~Ablation: Performance after removal of entanglement or replacement of quantum features by classical ones.\\
\addlinespace[2pt]
\rr 9.~Resources: Wall-clock time, classical pre- and post-processing, and energy.\\
\addlinespace[2pt]
\rr 10.~Evidence: Support by a theorem, numerical simulation, a hardware experiment, or an application.\\
\bottomrule
\end{tabular}\\[3pt]
\parbox{\columnwidth}{\footnotesize A claim that leaves several of these items unspecified should be regarded as preliminary.}
\end{table}

\begin{table*}[t]
\centering
\caption{Selected hardware demonstrations of quantum learning and related protocols, in chronological order}
\label{tab:experiments}
\begin{tabular}{@{}p{0.79cm}p{2.75cm}p{1.07cm}p{5.62cm}p{6.18cm}@{}}
\toprule
\rr Year  & \rr Platform  & \rr Qubits  & \rr Model and task  & \rr Reported outcome\\
\midrule
\rr 2017  & \rr Photonic simulator, NV spin  & \rr n/a  & \rr Bayesian Hamiltonian learning of an electron spin \cite{Wang2017QHL}  & \rr Parameter uncertainty $\approx10^{-5}$; model deficiencies detected from data\\
\addlinespace[2pt]
\rr 2019  & \rr Superconducting  & \rr 2  & \rr Kernel and variational classifiers, synthetic data \cite{Havlicek2019}  & \rr Accurate classification of data constructed for the feature map\\
\addlinespace[2pt]
\rr 2019  & \rr Trapped ions  & \rr 4  & \rr Born machine, bars-and-stripes data \cite{Zhu2019Training}  & \rr Target distribution learned; outcome depends on the classical optimiser\\
\addlinespace[2pt]
\rr 2021  & \rr Superconducting  & \rr 17  & \rr Kernel classifier, 67-dimensional cosmology data \cite{Peters2021Kernels}  & \rr Comparable to noiseless simulation and classical methods\\
\addlinespace[2pt]
\rr 2021  & \rr NMR  & \rr 4  & \rr Variational qPCA, image recognition \cite{Xin2021qPCA}  & \rr Principal components extracted in a proof of principle\\
\addlinespace[2pt]
\rr 2021  & \rr Photonic sensor network  & \rr n/a  & \rr Entanglement-assisted classification of radio-frequency signals \cite{Xia2021SLAEN}  & \rr Error probability reduced by entanglement\\
\addlinespace[2pt]
\rr 2022  & \rr Superconducting  & \rr 7  & \rr QCNN, symmetry-protected topological phase \cite{Herrmann2022QCNN}  & \rr Phase recognised from approximate ground states\\
\addlinespace[2pt]
\rr 2022  & \rr Trapped ions  & \rr 8  & \rr Born-machine prior for image generation \cite{Rudolph2022Digits}  & \rr Quality score slightly above a classical 16-bit prior\\
\addlinespace[2pt]
\rr 2022  & \rr Superconducting  & \rr 40  & \rr Learning with quantum memory \cite{Huang2022Science}  & \rr Fewer experiments than the randomised single-copy strategy; supports the proven separation\\
\addlinespace[2pt]
\rr 2024  & \rr Superconducting  & \rr 27  & \rr Covariant kernels, group-structured data \cite{Glick2024Covariant}  & \rr Kernel alignment on a group-structured task\\
\addlinespace[2pt]
\rr 2024  & \rr Superconducting oscillator and qubit  & \rr 1  & \rr Analogue reservoir for microwave signals \cite{Senanian2024Microwave}  & \rr High accuracy on raw low-power signals\\
\addlinespace[2pt]
\rr 2024  & \rr Neutral atoms  & \rr 108  & \rr Reservoir, classification and time series \cite{Kornjaca2024QRC}, preprint  & \rr Competitive with the classical baselines tested\\
\addlinespace[2pt]
\rr 2025  & \rr Superconducting  & \rr 16  & \rr Born machine in a drug-discovery pipeline \cite{GhaziVakili2025KRAS}  & \rr 15 molecules synthesised, 2 promising\\
\addlinespace[2pt]
\rr 2025  & \rr Superconducting  & \rr 100  & \rr Fixed-parameter entangled circuits, time-series forecasting \cite{Laskar2025QTS}  & \rr Prediction error reduced by the entangling layers; comparable to autoregressive baselines\\
\addlinespace[2pt]
\rr 2025  & \rr Superconducting  & \rr 65; 34  & \rr Out-of-time-order correlators; Hamiltonian-learning example, on a 103-qubit processor \cite{GoogleQAI2025Echoes}  & \rr 65 qubits: beyond known classical algorithms; 34 qubits: one parameter estimated from simulated data\\
\addlinespace[2pt]
\rr 2026  & \rr Superconducting  & \rr 10 to 60; 156  & \rr Covariant kernels, vehicle-scheduling data; subspace kernel, synthetic data \cite{Agliardi2025Kernels}  & \rr Real and synthetic data, compared with a classical kernel; single run with 156 qubits\\
\bottomrule
\end{tabular}\\[3pt]
\parbox{\textwidth}{\footnotesize ``Qubits'' is the number of qubits used in the learning experiment. ``Year'' is the year of the journal publication, or of the preprint where indicated. The last column summarises the comparison reported by the authors; it does not imply a comparison between hardware platforms.}
\end{table*}

\section{Relevance of quantum machine learning for classical learning problems}\label{sec:relevance}

\begin{figure*}[t]
\centering
\begin{tikzpicture}[
    font=\footnotesize,
    x=1cm, y=1cm,
    >={Stealth[length=1.8mm,width=1.3mm]},
    question/.style={draw, line width=0.6pt, rounded corners=3pt,
                     minimum width=5.8cm, text width=5.45cm, minimum height=1.3cm, align=flush center},
    start/.style={question, line width=0.9pt, font=\footnotesize\bfseries},
    outcome/.style={draw, line width=0.8pt, rounded corners=3pt,
                    text width=10.5cm, minimum height=1.55cm, align=flush left, inner sep=5pt},
    flow/.style={->, line width=0.6pt},
    lab/.style={font=\footnotesize, inner sep=1.5pt},
]
\def\xq{2.9}    
\def\xo{12.33}  
\def\dy{1.86}   
\node[start] (s) at (\xq,0) {Learning problem currently\\ solved with classical ML};
\node[question] (q1) at (\xq,-1*\dy) {Does the learner receive fresh quantum states that it can store and process coherently?};
\node[question] (q2) at (\xq,-2*\dy) {Are the data stored measurement records of a quantum system?};
\node[question] (q3) at (\xq,-3*\dy) {Is a weak physical signal, e.g., a few-photon or microwave signal, accessible before detection?};
\node[question] (q4) at (\xq,-4*\dy) {Do the data have group, periodic, or symmetry structure matched to interference?};
\node[question] (q5) at (\xq,-5*\dy) {Are samples or parameters scarce, or is the task temporal or sequential?};
\node[outcome] (o1) at (\xo,-1*\dy) {%
  \textbf{Coherent learning from quantum data:} quantum memory, joint measurements, qPCA (Secs.~\ref{sec:linalg_qpca} and \ref{sec:qdata_memory})\\[1pt]
  Baseline: best protocol that measures one copy at a time\\[1pt]
  Evidence: proven exponential separations; experiment with 40 qubits};
\node[outcome] (o2) at (\xo,-2*\dy) {%
  \textbf{Classical learning from quantum records:} classical shadows, neural decoders, Hamiltonian learning (Secs.~\ref{sec:qdata} and \ref{sec:ml4q})\\[1pt]
  Baseline: physics-based estimators applied to the same records\\[1pt]
  Evidence: proven sample bounds; decoding of data from quantum hardware};
\node[outcome] (o3) at (\xo,-3*\dy) {%
  \textbf{Physical-layer learning:} entangled sensor networks, analogue quantum reservoirs (Secs.~\ref{sec:reservoir} and \ref{sec:qdata_sensing})\\[1pt]
  Baseline: optimal receiver without entanglement at equal signal energy\\[1pt]
  Evidence: reduced error probability in theory and experiment};
\node[outcome] (o4) at (\xo,-4*\dy) {%
  \textbf{Symmetry-adapted models:} covariant kernels, equivariant circuits (Secs.~\ref{sec:var_arch} and \ref{sec:kern_sep})\\[1pt]
  Baseline: classical kernels with the same symmetry; structured solvers\\[1pt]
  Evidence: proven conditional separation; no advantage established in experiments};
\node[outcome] (o5) at (\xo,-5*\dy) {%
  \textbf{Compact models:} reservoirs, extreme learning machines, shallow structured circuits (Secs.~\ref{sec:reservoir} and \ref{sec:rel_regimes})\\[1pt]
  Baseline: Gaussian processes, kernels, small autoregressive or recurrent models\\[1pt]
  Evidence: comparable accuracy on small tasks in simulations and experiments};
\node[draw, line width=0.8pt, rounded corners=3pt, anchor=north west,
      text width=17.4cm, inner sep=5pt, align=flush left] (fin) at ({\xq-2.9},{-5*\dy-1.2}) {%
  \textbf{Otherwise:} classical ML is recommended at present. Spectral and linear-algebra methods, such as qPCA, phase estimation, and structured matrix inversion, become relevant with fault-tolerant hardware (Secs.~\ref{sec:linalg} and \ref{sec:perspective}).};
\draw[flow] (s.south) -- (q1.north);
\foreach \a/\b in {q1/q2,q2/q3,q3/q4,q4/q5}{\draw[flow] (\a.south) -- node[lab, right] {no} (\b.north);}
\draw[flow] (q5.south) -- node[lab, right] {no} (q5.south |- fin.north);
\foreach \i in {1,2,3,4,5}{\draw[flow] (q\i.east) -- node[lab, above] {yes} (o\i.west);}
\end{tikzpicture}
\caption{Decision procedure for assessing the suitability of a quantum model for a learning problem that is currently solved with classical ML. The procedure starts from the data that are available to the learner, since stored measurement records and fresh quantum states permit different protocols. Each outcome lists a candidate model class, the baseline for comparison, and the present evidence (Sec.~\ref{sec:intro_terms}). The criteria are qualitative, and a positive answer identifies a candidate model class. The criterion of Table~\ref{tab:regimes} and the resources of Table~\ref{tab:checklist} should be quantified before an experiment.}
\label{fig:decision}
\end{figure*}
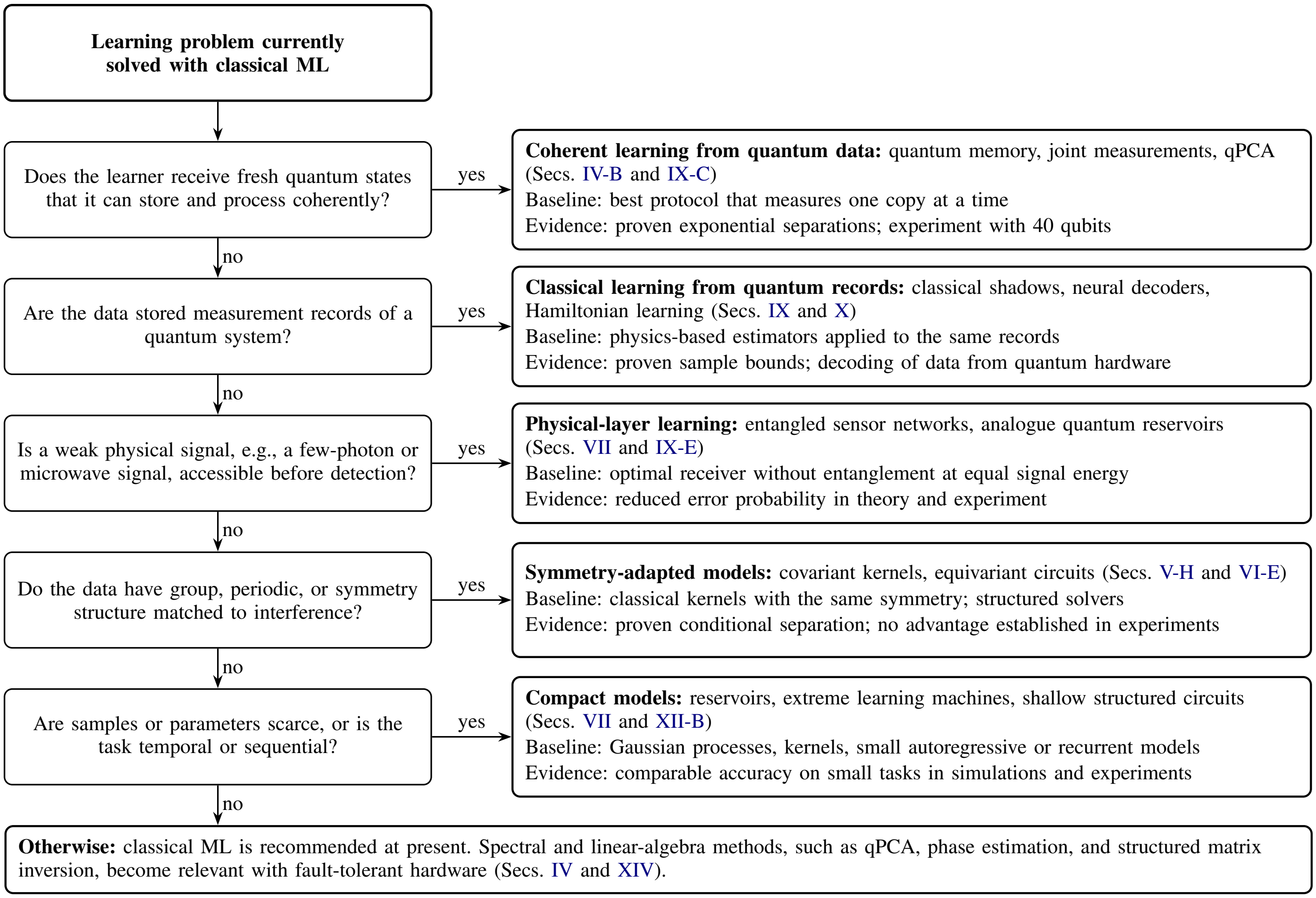

Classification, forecasting, generative modelling, and detection are commonly solved with classical ML. This section assesses the suitability of quantum models for such problems. First, the mapping of a classical learning problem onto a quantum model is described. Second, candidate regimes for quantum-enhanced learning are discussed together with the available evidence. Finally, the limitations that at present prevent computational benefits are stated. The discussion is summarised in the decision procedure of Fig.~\ref{fig:decision}, which relates the type of the available data to a candidate model class, the corresponding classical baseline, and the present evidence.

\subsection{Mapping a classical learning problem onto a quantum model}\label{sec:rel_mapping}

The mapping involves four decisions, each of which is governed by the principles of Sec.~\ref{sec:physics}.
\begin{enumerate}
\item Origin of the data: If the data are produced by a quantum system, such as a simulator, a quantum sensor, or a quantum network, the QQ and QC settings apply, and the results of Sec.~\ref{sec:qdata} become available. If the data are classical, the encoding cost and the readout cost should be included in every comparison (Secs.~\ref{sec:data_encoding} and \ref{sec:data_qram}).
\item Structure of the data: Known structure, such as a group symmetry, periodicity, a banded, Toeplitz, or Hankel covariance, or a physical prior, should be identified first, since it determines both the inductive bias of the quantum model (Secs.~\ref{sec:kern_sep} and \ref{sec:var_arch}) and the cost of encoding \cite{Laskar2023Toeplitz}.
\item Model class: The task determines the choice, i.e., kernels or PQCs for classification and regression, reservoirs and extreme learning machines for temporal data, Born machines for generative modelling, phase-estimation-based methods for spectral problems, and amplitude amplification for search and detection. Table~\ref{tab:mapping} lists common tasks with the corresponding quantum model classes, the present evidence, and the main limitation.
\item Resources and baselines: The number of qubits, the encoding gates, the shot budget, and the cost of error mitigation should be estimated before an experiment, and strong classical baselines should be selected using the checklist of Table~\ref{tab:checklist}.
\end{enumerate}
In communications, for instance, symbol detection from noisy observations can be formulated as a classification problem and addressed with a quantum $k$-nearest-neighbour classifier \cite{Koya2023Classification}. Detection can also be formulated as a search problem for amplitude amplification \cite{Botsinis2013QMUD}. The two formulations have different resource requirements, and the choice between them is part of the mapping.

\begin{table*}[t]
\centering
\caption{Mapping of common classical learning tasks onto quantum model classes}
\label{tab:mapping}
\begin{tabular}{@{}p{3.24cm}p{3.56cm}p{4.75cm}p{5.29cm}@{}}
\toprule
\rr Classical task  & \rr Quantum model class  & \rr Present evidence  & \rr Main limitation\\
\midrule
\rr Classification, regression  & \rr Quantum kernels, PQCs (Secs.~\ref{sec:variational}, \ref{sec:kernels})  & \rr Proven conditional separations; experiments with up to 156 qubits, no advantage established  & \rr Concentration, data loading, strong classical baselines\\
\addlinespace[2pt]
\rr Time-series forecasting, signal prediction  & \rr Reservoirs, extreme learning machines, structured entangled circuits (Sec.~\ref{sec:reservoir})  & \rr Experiments with up to 108 atoms, reported in a preprint; performance comparable to classical baselines on small tasks  & \rr Shot cost of features; no proven separation\\
\addlinespace[2pt]
\rr Generative modelling of molecules and images  & \rr Born machines, hybrid priors (Sec.~\ref{sec:generative})  & \rr Proven conditional separations; one drug-discovery pipeline  & \rr Isolating the quantum contribution; trainability\\
\addlinespace[2pt]
\rr Dimensionality reduction, spectral estimation  & \rr qPCA, phase estimation (Sec.~\ref{sec:linalg_qpca})  & \rr Proven separation for quantum data; small experiments  & \rr Requires fault tolerance; dequantised for classical low-rank data\\
\addlinespace[2pt]
\rr Filtering, regression with structured matrices  & \rr Matrix inversion with structured Hamiltonian simulation (Sec.~\ref{sec:linalg_hhl})  & \rr Complexity analyses; numerical simulations  & \rr Requires fault tolerance; readout; fast classical structured solvers\\
\addlinespace[2pt]
\rr Detection and search  & \rr Amplitude amplification (Sec.~\ref{sec:app_comm})  & \rr Proven quadratic query reduction  & \rr Requires fault tolerance for useful sizes; oracle cost\\
\addlinespace[2pt]
\rr Learning properties of physical systems  & \rr Classical shadows, quantum memory (Sec.~\ref{sec:qdata})  & \rr Proven exponential separations; experiment with 40 qubits  & \rr Transduction of external quantum data\\
\addlinespace[2pt]
\rr Sequential decision-making  & \rr Quantum agents, PQC policies (Sec.~\ref{sec:var_rl})  & \rr Proven conditional separations; experiment with a photonic agent  & \rr Coherent access to the environment\\
\bottomrule
\end{tabular}\\[3pt]
\parbox{\textwidth}{\footnotesize The types of evidence are defined in Sec.~\ref{sec:intro_terms}. ``Requires fault tolerance'' refers to a useful problem scale.}
\end{table*}

\subsection{Candidate regimes for quantum-enhanced learning}\label{sec:rel_regimes}

The presence of scarce data, small models, or structured data does not imply that classical learning is suboptimal. Classical kernels, Gaussian processes, Bayesian models, and models with physical priors perform well in these settings. A claim of suboptimality requires a task, a comparator, a resource budget, and a performance criterion. We call a regime a candidate if a quantum mechanism is known that could reduce one well-defined resource. Table~\ref{tab:regimes} lists five such regimes. For each regime, the mechanism, the evidence, and the limitations are stated, followed by a discussion of figures of merit beyond accuracy.

\begin{table*}[t]
\centering
\caption{Candidate regimes for quantum-enhanced learning, with the resource that could be reduced, the comparator, and the criterion that a claim should specify}
\label{tab:regimes}
\begin{tabular}{@{}p{2.53cm}p{2.63cm}p{4.21cm}p{3.16cm}p{3.89cm}@{}}
\toprule
\rr Regime  & \rr Resource  & \rr Classical comparator  & \rr Criterion  & \rr Status\\
\midrule
\rr Few training samples  & \rr Number of samples  & \rr Gaussian processes, kernels with physical priors, Bayesian models  & \rr Test error at equal number of samples  & \rr Proven upper bounds for quantum models only; no separation for practical data\\
\addlinespace[2pt]
\rr Constrained parameter budget  & \rr Trainable parameters  & \rr Classical models of equal size, classical surrogates  & \rr Test error at equal parameters and stated shot budget  & \rr Numerical evidence on small instances; hardware cost is set by shots\\
\addlinespace[2pt]
\rr Structured or symmetric data  & \rr Running time  & \rr Classical kernels with the same symmetry, structured solvers  & \rr Time to a stated accuracy  & \rr Proven conditional separation; no advantage established in experiments\\
\addlinespace[2pt]
\rr Data of quantum origin  & \rr Copies or experiments  & \rr Best protocol without quantum memory  & \rr Number of copies at a stated accuracy  & \rr Proven exponential separations; support from finite-size experiments\\
\addlinespace[2pt]
\rr Weak physical signals  & \rr Signal energy or interrogation time  & \rr Optimal receiver without entanglement at equal energy  & \rr Error probability  & \rr Reduced error probability in theory and experiment\\
\bottomrule
\end{tabular}
\end{table*}

\paragraph{Learning from few training samples} In many scientific and engineering problems, data are scarce or expensive, for example in medical diagnostics, materials discovery, or rare-event detection. For quantum models, the generalisation error can be bounded by the number of trainable gates, independently of the dimension of the Hilbert space \cite{Caro2022Generalization}, or by the information that the encoded states carry about the training data \cite{Banchi2021Generalization}. These bounds show that learning from few samples is possible, but they do not imply an improvement over classical learning. Models that respect the symmetries of the data can require fewer training samples than unstructured quantum models \cite{Larocca2022GroupInvariant,Meyer2023Symmetry}, and for learning quantum processes, entangled training data reduce the number of samples needed \cite{Sharma2022NFL}. On classical data, the empirical evidence is limited to comparable accuracy on small tasks \cite{Peters2021Kernels,Kornjaca2024QRC}, and data can make classical models competitive even for problems designed around quantum computation \cite{Huang2021PowerData}. Hence, a benefit in this regime should be shown against Gaussian processes, kernel methods with physical priors, and Bayesian models, at an equal number of samples.

\paragraph{Learning with a constrained parameter budget} Large classical models have millions to billions of parameters, and compact models are attractive for edge devices and for interpretable modelling. On small tasks, reservoir models, in which only a linear readout is trained, have shown performance comparable to that of the classical baselines tested \cite{Kornjaca2024QRC}. The effective dimension of small quantum neural networks was found numerically to exceed that of classical networks with the same number of parameters \cite{Abbas2021}. This quantity is a proposed measure of capacity whose relation to generalisation is debated, and it does not establish an advantage. Moreover, the number of parameters is not the relevant cost on quantum hardware. The cost is set by circuit executions and shots (Sec.~\ref{sec:hw_shots}), and compact quantum models can often be emulated by classical surrogates or random Fourier features of similar size \cite{Schreiber2023Surrogates,Sweke2025RFF}.

\paragraph{Learning from structured or symmetric data} Data with group structure, periodicity, or physical symmetry match the operations that interference implements efficiently (Sec.~\ref{sec:phys_holevo}). The provable separation of Sec.~\ref{sec:kern_sep} exploits the group structure of the discrete logarithm. Covariant kernels exploit group structure in data and have been tested on processors \cite{Glick2024Covariant}, and equivariant models build symmetries into the circuit \cite{Nguyen2024Equivariant}. However, structure also enables fast classical algorithms, and a quantum benefit requires structure that is processed efficiently by quantum algorithms but not by classical ones.

\paragraph{Learning from data of quantum origin} When the data are quantum states, learners with quantum memory need exponentially fewer experiments than learners without it for specified task families, with support from finite-size experiments (Sec.~\ref{sec:qdata_memory}). Classical learners trained on shadow data predict properties of many-body systems efficiently within a phase (Sec.~\ref{sec:qdata_shadows}). Among the five regimes, this one has the strongest theoretical and experimental support. Its limitation is practical, since quantum data have to be produced on, or transduced into, the quantum processor.

\paragraph{Learning from weak physical signals} When the signal is weak, for example a few photons at a radio-frequency or optical receiver, the performance of a classical learner is limited by the measurement itself. Entangled sensor networks reduce the error probability of signal classification at fixed resources in theory \cite{ZhuangZhang2019} and in experiment \cite{Xia2021SLAEN}, and analogue quantum reservoirs process microwave signals before digitisation \cite{Senanian2024Microwave}. Here, the benefit is measured in error probability or sensitivity and is not computational.

\paragraph{Figures of merit beyond accuracy and complexity} Further figures of merit include sample efficiency, the energy and latency per inference, interpretability, and robustness. The Fourier representation of Sec.~\ref{sec:data_fourier} makes the frequency content of a quantum model explicit, which supports interpretation. For quantum data, sample efficiency is supported by theorems; for classical data, it is an open question. Benefits in energy and latency have not been established for current hardware, where control electronics, cryogenics, and repeated circuit executions dominate the cost.

\subsection{Present limitations for computational benefits}\label{sec:rel_limits}

The main limitations that prevent computational benefits of current quantum models for practical learning problems on classical data are as follows.
\begin{enumerate}
\item Data loading: Generic classical data require encoding circuits of size comparable to the data, and most QRAM-based speedups are lost when the memory is counted as active hardware (Sec.~\ref{sec:data_qram}).
\item Readout and sampling cost: Outputs are expectation values estimated from shots, and exponentially small quantities cannot be resolved efficiently (Sec.~\ref{sec:phys_shots}).
\item Trainability and simulability: Unstructured models are difficult to train because of barren plateaus, and many trainable structured models can be simulated classically (Sec.~\ref{sec:var_sim}).
\item Noise: Under contractive noise, signals decay exponentially with circuit depth, and error mitigation has a sampling cost that grows exponentially for broad classes of protocols (Secs.~\ref{sec:phys_noise} and \ref{sec:hw_mitigation}).
\item Absence of natural separations: Proven separations for classical data hold under cryptographic assumptions, in restricted access models, or for quantum-generated labels, and none has been established for practical data (Sec.~\ref{sec:data_settings}).
\item Benchmarking: In systematic benchmarks, standard classical models often outperform the quantum models tested (Sec.~\ref{sec:hw_bench}).
\end{enumerate}
These limitations do not exclude quantum benefits for classical data, but they define the conditions that future proposals should address.

\section{Applications across disciplines}\label{sec:applications}

This section assesses prospective applications of QML with the types of evidence of Sec.~\ref{sec:intro_terms}. Figure~\ref{fig:evidence} summarises our assessment across model families. The ratings follow the criteria of Table~\ref{tab:rubric}, which also lists the studies on which each rating is based. The ratings do not reflect the quality of the individual studies.

\begin{figure*}[t]
\centering
\begin{tikzpicture}[x=1cm, y=1cm, font=\footnotesize]
\def\xc{4.85}   
\def\cw{1.85}   
\def\cg{0.12}   
\def\rh{0.56}   
\def\rg{0.12}   
\def\xe{12.95}  
\newcommand{\evcell}[3]{
  \draw[line width=0.5pt, rounded corners=2pt] ({#1},{#2-\rh/2}) rectangle ++(\cw,\rh);
  \foreach \k in {0,1,2}{%
    \pgfmathsetmacro{\cx}{#1+\cw/2+(\k-1)*0.26}
    \ifnum\k<#3 \fill (\cx,#2) circle (0.085);
    \else \draw[line width=0.45pt] (\cx,#2) circle (0.08); \fi}}
\node[anchor=base west, font=\footnotesize\bfseries, inner sep=0pt] at (0,0.16) {Model family or task};
\foreach \t [count=\j from 0] in {Theorem, Numerics, Hardware, Application}
  \node[anchor=base, align=center, font=\footnotesize\bfseries, inner sep=0pt]
    at ({\xc+\j*(\cw+\cg)+\cw/2},0.16) {\t};
\node[anchor=base west, font=\footnotesize\bfseries, inner sep=0pt] at (\xe,0.16) {Example discussed in text};
\draw[line width=0.4pt] (0,0) -- (17.75,0);
\foreach \name/\lT/\lN/\lH/\lA/\ex [count=\i] in {
    {Linear algebra: HHL, qPCA}/3/1/1/0/{4-qubit NMR qPCA},
    {Variational models, QCNNs}/2/3/1/0/{7-qubit QCNN},
    {Quantum kernels}/2/3/2/0/{156-qubit synthetic-data kernel},
    {Reservoirs, fixed circuits}/1/2/2/0/{108-atom QRC, preprint},
    {Generative: Born machines}/2/2/2/1/{16-qubit prior, drug design},
    {Quantum data: shadows, memory}/3/2/3/1/{40-qubit quantum memory},
    {Hamiltonian learning, sensing}/3/1/3/0/{entangled sensor network},
    {ML for quantum technology}/0/2/2/2/{neural decoder, device data}}{
  \pgfmathsetmacro{\yy}{-0.2-\rh/2-(\i-1)*(\rh+\rg)}
  \node[anchor=west, inner sep=0pt] at (0,\yy) {\name};
  \evcell{\xc}{\yy}{\lT}
  \evcell{\xc+(\cw+\cg)}{\yy}{\lN}
  \evcell{\xc+2*(\cw+\cg)}{\yy}{\lH}
  \evcell{\xc+3*(\cw+\cg)}{\yy}{\lA}
  \node[anchor=west, inner sep=0pt] at (\xe,\yy) {\ex};
}
\pgfmathsetmacro{\yl}{-0.2-8*(\rh+\rg)-0.45}
\draw[line width=0.4pt] (0,{\yl+0.42}) -- (17.75,{\yl+0.42});
\node[anchor=west, inner sep=0pt] at (0,\yl) {Rating (Table~\ref{tab:rubric}):};
\foreach \lv/\lab [count=\j from 0] in {0/none, 1/level 1, 2/level 2, 3/level 3}{
  \pgfmathsetmacro{\xl}{\xc+\j*3.0}
  \def\cw{1.0}
  \evcell{\xl}{\yl}{\lv}
  \node[anchor=west, inner sep=0pt] at ({\xl+1.12},\yl) {\lab};
}
\end{tikzpicture}
\caption{Evidence map of quantum machine learning. Rows are model families and task classes; columns are the four types of evidence of Sec.~\ref{sec:intro_terms}, namely theorem, numerical evidence, hardware demonstration, and application-level evidence. The number of filled dots is the rating according to the criteria and studies of Table~\ref{tab:rubric}; the right-hand column names one hardware demonstration discussed in the text.}
\label{fig:evidence}
\end{figure*}

\begin{table*}[t]
\centering
\caption{Upper part: criteria for the ratings of Fig.~\ref{fig:evidence}. Lower part: studies on which each rating is based}
\label{tab:rubric}
\begin{tabular}{@{}p{2.84cm}p{3.58cm}p{3.47cm}p{3.68cm}p{2.84cm}@{}}
\toprule
\rr   & \rr Theorem  & \rr Numerics  & \rr Hardware  & \rr Application\\
\midrule
\rr Level 1  & \rr Structural results or bounds for the model class  & \rr Simulation of selected instances  & \rr Proof of principle with at most ten qubits  & \rr One documented case\\
\addlinespace[2pt]
\rr Level 2  & \rr Separation from classical learners under an assumption or in a restricted model  & \rr Scaling study or comparison with classical baselines  & \rr More than ten qubits and a comparison with a classical method  & \rr Several independent cases\\
\addlinespace[2pt]
\rr Level 3  & \rr Unconditional separation or proven optimality of a resource  & \rr Benchmark over many datasets, or simulation beyond 100 qubits  & \rr Measured gain over a conventional strategy, supported by a theorem for the same task  & \rr Routine use\\
\midrule
\rr Linear algebra  & \rr \cite{Costa2022Optimal,Kimmel2017}  & \rr \cite{LASKAR_TCASI}  & \rr \cite{Xin2021qPCA,Li2021ResonantqPCA}  & \rr none\\
\addlinespace[2pt]
\rr Variational models  & \rr \cite{Jerbi2021Policies,Ragone2024Lie}  & \rr \cite{Bermejo2026QCNN,Bowles2024Benchmark}  & \rr \cite{Herrmann2022QCNN}  & \rr none\\
\addlinespace[2pt]
\rr Quantum kernels  & \rr \cite{LiuArunachalamTemme2021}  & \rr \cite{Bowles2024Benchmark,Huang2021PowerData}  & \rr \cite{Peters2021Kernels,Agliardi2025Kernels}  & \rr none\\
\addlinespace[2pt]
\rr Reservoirs, fixed circuits  & \rr \cite{Innocenti2023QELM}  & \rr \cite{FujiiNakajima2017,Laskar2025QTS}  & \rr \cite{Kornjaca2024QRC,Laskar2025QTS}  & \rr none\\
\addlinespace[2pt]
\rr Generative models  & \rr \cite{Pirnay2023Density,Gao2022Correlations}  & \rr \cite{Gao2022Correlations,GhaziVakili2025KRAS}  & \rr \cite{GhaziVakili2025KRAS}  & \rr \cite{GhaziVakili2025KRAS}\\
\addlinespace[2pt]
\rr Quantum data  & \rr \cite{ChenCotlerHuangLi2021,Huang2022Science}  & \rr \cite{Huang2022ScienceML}  & \rr \cite{Huang2022Science}  & \rr \cite{Elben2023Toolbox}\\
\addlinespace[2pt]
\rr Hamiltonian learning, sensing  & \rr \cite{HuangTongFangSu2023,ZhuangZhang2019}  & \rr \cite{Wiebe2014QHL}  & \rr \cite{Xia2021SLAEN}  & \rr none\\
\addlinespace[2pt]
\rr ML for quantum technology  & \rr none  & \rr \cite{CarleoTroyer2017,CarrasquillaMelko2017}  & \rr \cite{Bausch2024AlphaQubit,Patra2026QCSC}  & \rr \cite{Bausch2024AlphaQubit,Alexeev2025AI4QC}\\
\bottomrule
\end{tabular}\\[3pt]
\parbox{\textwidth}{\footnotesize The highest criterion that is met determines the rating. ``Fixed circuits'' includes extreme learning machines and fixed-parameter entangled circuits.}
\end{table*}

\subsection{Physics and chemistry}\label{sec:app_phys}

The applications that match the capabilities of QML most directly concern data of quantum origin. Learning phases of matter from measurement snapshots, predicting ground-state properties from classical shadows, characterising noise in quantum processors, and learning Hamiltonians of materials or molecules are supported by theorems, by hardware demonstrations, or by both \cite{Huang2022ScienceML,Herrmann2022QCNN,Wang2017QHL,GoogleQAI2025Echoes}. In NMR spectroscopy, quantum processors that simulate many-body spin dynamics could serve as the forward model in Bayesian inference of molecular structure, a direction motivated by recent OTOC experiments \cite{GoogleQAI2025Echoes}. These applications benefit from the physical match between the data and the device, and their main limitation is the interface between the source of the data and the processor.

\subsection{Life sciences}\label{sec:app_bio}

In the life sciences, a representative QML example is the hybrid generative pipeline for KRAS inhibitors, which produced synthesised and experimentally tested molecules \cite{GhaziVakili2025KRAS}. In the near term, QML is expected to serve as one component of larger classical pipelines, and its contribution should be isolated by ablation (Table~\ref{tab:checklist}). In the longer term, fault-tolerant simulation of molecules could also generate training data that are difficult to obtain classically.

\subsection{Wireless communications and sensing}\label{sec:app_comm}

Wireless communication involves numerous learning and inference problems, including channel estimation, beam management, resource allocation, modulation classification, and symbol detection. Quantum-assisted processing has been studied for maximum-likelihood multi-user detection based on Grover search, where the number of search queries is reduced quadratically \cite{Botsinis2013QMUD}, for symbol detection \cite{Koya2023Classification}, and for eigenspectrum estimation in large antenna arrays \cite{LASKAR_TCASI}. The use of QML in future communication networks has been surveyed in~\cite{Nawaz2019QML6G}, and the broader role of quantum technologies in wireless systems has been reviewed in~\cite{Hanzo2012wireless}. When the data are classical baseband samples, the considerations of Secs.~\ref{sec:data_qram} and \ref{sec:kernels} apply unchanged, i.e., the data have to be loaded, and the models have to be compared with strong classical baselines. To our knowledge, an improvement over such baselines has not yet been shown. In addition, most of these algorithms require fault-tolerant hardware at the array sizes of practical interest.

Quantum resources can also be employed at the physical layer. Analogue quantum reservoirs can process microwave signals before digitisation \cite{Senanian2024Microwave}, and entangled sensor networks can classify radio-frequency signals with a lower error probability than separable sensors \cite{ZhuangZhang2019,Xia2021SLAEN}. In this regime, the relevant resource is the signal itself, often only a few photons, and the benefit of entanglement and quantum measurement can be quantified by physical measures such as the error probability. Quantum networks that distribute entanglement between sensors and processors would make QQ learning (Sec.~\ref{sec:qdata_memory}) applicable to data gathered over large distances.

\subsection{Energy and industrial data}\label{sec:app_industry}

Industrial studies have applied quantum kernels to energy scheduling data with up to 60 qubits \cite{Agliardi2025Kernels} and quantum reservoirs to image and time-series data with up to 108 atoms \cite{Kornjaca2024QRC}. These studies provide engineering tests of scale, noise, and workflow integration, in particular when they report the items of Table~\ref{tab:checklist}, such as strong classical baselines and ablations.

\section{Perspective and roadmap}\label{sec:perspective}

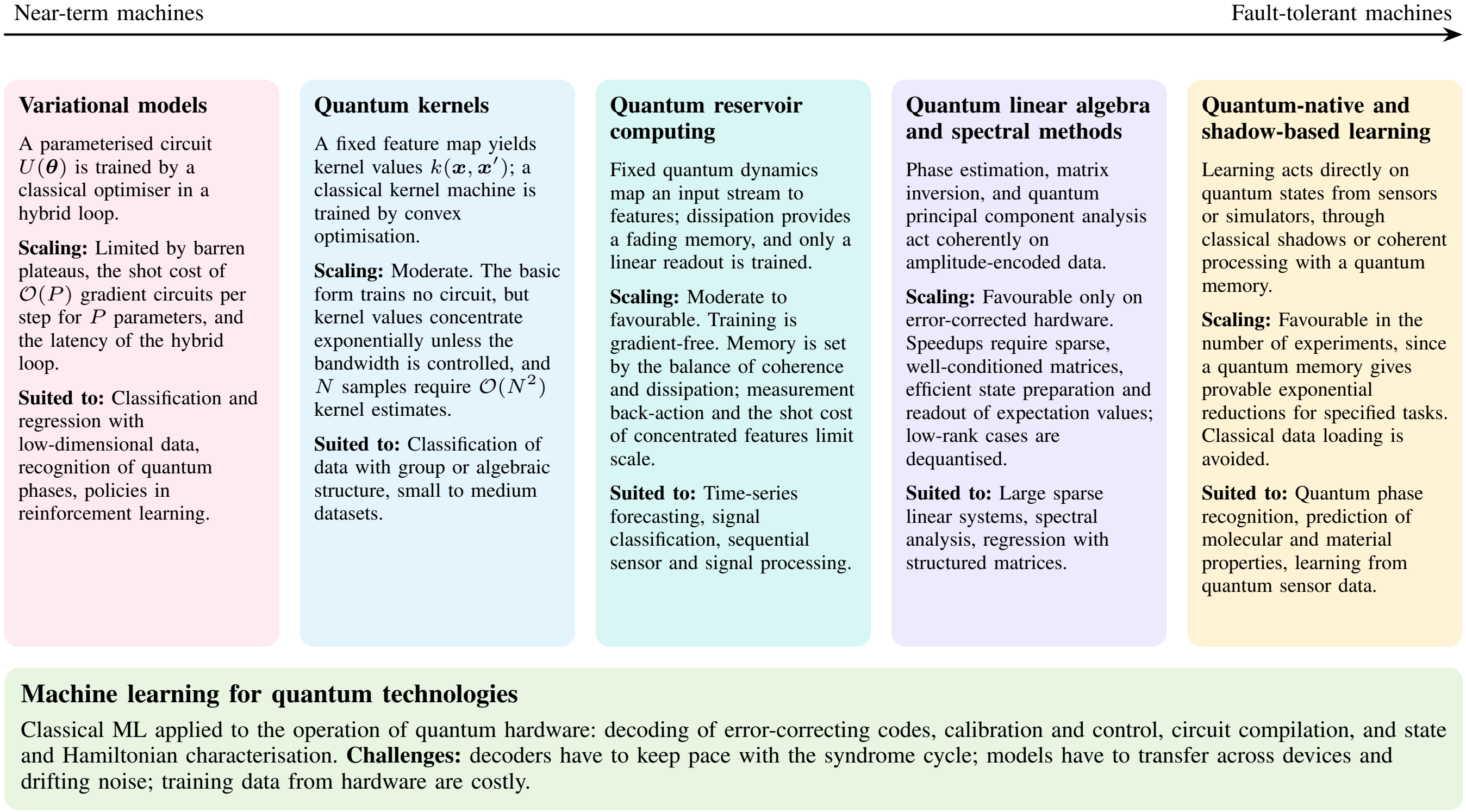
\begin{figure*}[t]
\centering
\setlength{\famH}{6.9cm}%
\begin{tikzpicture}[>={Stealth[length=2.4mm]}]
\draw[->, line width=0.8pt] (0,0.55) -- (17.75,0.55);
\node[anchor=south west, font=\footnotesize] at (0,0.6) {Near-term machines};
\node[anchor=south east, font=\footnotesize] at (17.75,0.6) {Fault-tolerant machines};
\foreach \col/\ttl/\body/\scl/\prb [count=\k from 0] in {
  famVar/{Variational models}/
    {A parameterised circuit $U(\vth)$ is trained by a classical optimiser in a hybrid loop.}/
    {Limited by barren plateaus, the shot cost of $\calO(P)$ gradient circuits per step for $P$ parameters, and the latency of the hybrid loop.}/
    {Classification and regression with low-dimensional data, recognition of quantum phases, policies in reinforcement learning.},
  famKer/{Quantum kernels}/
    {A fixed feature map yields kernel values $k(\vx,\vx')$; a classical kernel machine is trained by convex optimisation.}/
    {Moderate. The basic form trains no circuit, but kernel values concentrate exponentially unless the bandwidth is controlled, and $N$ samples require $\calO(N^2)$ kernel estimates.}/
    {Classification of data with group or algebraic structure, small to medium datasets.},
  famRes/{Quantum reservoir computing}/
    {Fixed quantum dynamics map an input stream to features; dissipation provides a fading memory, and only a linear readout is trained.}/
    {Moderate to favourable. Training is gradient-free. Memory is set by the balance of coherence and dissipation; measurement back-action and the shot cost of concentrated features limit scale.}/
    {Time-series forecasting, signal classification, sequential sensor and signal processing.},
  famLin/{Quantum linear algebra and spectral methods}/
    {Phase estimation, matrix inversion, and quantum principal component analysis act coherently on amplitude-encoded data.}/
    {Favourable only on error-corrected hardware. Speedups require sparse, well-conditioned matrices, efficient state preparation and readout of expectation values; low-rank cases are dequantised.}/
    {Large sparse linear systems, spectral analysis, regression with structured matrices.},
  famQnt/{Quantum-native and shadow-based learning}/
    {Learning acts directly on quantum states from sensors or simulators, through classical shadows or coherent processing with a quantum memory.}/
    {Favourable in the number of experiments, since a quantum memory gives provable exponential reductions for specified tasks. Classical data loading is avoided.}/
    {Quantum phase recognition, prediction of molecular and material properties, learning from quantum sensor data.}}{
  \fill[\col, rounded corners=5pt] ({\k*3.6},0) rectangle ++(3.35,-\famH);
  \node[anchor=north west, inner sep=0pt, text=black] at ({\k*3.6+0.17},-0.2) {\fampanel{\ttl}{\body}{\scl}{\prb}};
}
\node[fill=famAIQ, rounded corners=5pt, anchor=north west, inner sep=0.2cm, text=black] at (0,{-\famH-0.25cm}) {%
  \parbox[t]{17.35cm}{\footnotesize\raggedright
      {\small\bfseries Machine learning for quantum technologies\par}\vspace{3pt}
      Classical ML applied to the operation of quantum hardware: decoding of error-correcting codes, calibration and control, circuit compilation, and state and Hamiltonian characterisation. \textbf{Challenges:} decoders have to keep pace with the syndrome cycle; models have to transfer across devices and drifting noise; training data from hardware are costly.\par}};
\end{tikzpicture}
\caption{Families of quantum learning models, ordered from methods for near-term machines on the left to methods that benefit from fault-tolerant machines on the right. Each panel gives the model, its scaling behaviour, and the problems to which it is suited. In the rightmost panel, classical shadows are available on present devices, whereas coherent processing with quantum memory at scale requires fault tolerance. The lower band shows the converse direction, namely the use of ML for quantum technologies.}
\label{fig:families}
\end{figure*}

This section presents a perspective on possible quantum benefits for learning problems, organised by hardware generation (Table~\ref{tab:roadmap}) and by model family (Fig.~\ref{fig:families}). The roadmap indicates which problems become accessible at each stage and which prerequisites are needed, without a forecast of dates. Numbers of logical qubits are not assigned to the stages, since feasibility depends jointly on the number of logical qubits, the logical depth, the number of non-Clifford gates, the logical error rate, and the cost of state preparation and measurement, and it has to be established for each problem instance. Table~\ref{tab:roadmap} lists, for typical protocols, the resources that a hardware estimate should cover.

\begin{table*}[t]
\centering
\caption{Staged roadmap for quantum benefits in learning problems}
\label{tab:roadmap}
\begin{tabular}{@{}p{2.10cm}p{4.63cm}p{5.37cm}p{4.73cm}@{}}
\toprule
\rr Stage  & \rr Candidate learning problems and role of the device  & \rr Dominant resources  & \rr Key prerequisites\\
\midrule
\rr Noisy processors  & \rr Reservoirs and structured circuits for signals; kernels for group-structured data; learning from data generated on chip; physical-layer learning with sensors. Role: testbed for inductive bias and scaling, processing of weak signals, source of training data  & \rr Circuit volume limited by the two-qubit error rate; $\calO(\epsilon^{-2})$ shots per expectation value; $\calO(N^2)$ overlaps for a kernel on $N$ points; mitigation overhead $\gamma^2$  & \rr Shot-efficient readout; concentration-free encoding; strong classical baselines and ablations; co-design with native dynamics\\
\addlinespace[2pt]
\rr Early fault tolerance  & \rr Heisenberg-limited Hamiltonian learning; learning with quantum memory; small-scale density-matrix exponentiation. Role: coherent processing of quantum data with proven savings in the number of experiments  & \rr Two-copy Bell measurement: $2n$ qubits, one layer of Clifford gates; density-matrix exponentiation: $\calO(t^2/\epsilon_{\mathrm{s}})$ copies, $\calO(n)$ non-Clifford controlled swaps per copy; Hamiltonian learning: total evolution time $\calO(\epsilon^{-1})$  & \rr Fast, accurate decoders; logical-level resource estimates; storage of several copies; transduction from sensors to processors\\
\addlinespace[2pt]
\rr Fault tolerance  & \rr qPCA and phase estimation on quantum data; matrix functions for structured problems without fast classical solvers; generative models trained on quantum simulation data. Role: computational speedups for problems with quantum structure  & \rr qPCA: $\calO(\delta_{\mathrm{r}}^{-2}\epsilon_{\mathrm{s}}^{-1})$ copies; matrix inversion: $\calO(\kappa\log\epsilon^{-1})$ queries to a block encoding, each with its own gate cost; logical error rate below the inverse circuit volume  & \rr Efficient data access without generic QRAM; natural learning problems with provable separations; end-to-end cost accounting\\
\bottomrule
\end{tabular}\\[3pt]
\parbox{\textwidth}{\footnotesize The stages are defined by the hardware regime. The third column gives leading-order resources for typical protocols, with $n$ system qubits, evolution time $t$, eigenvalue resolution $\delta_{\mathrm{r}}$, simulation error $\epsilon_{\mathrm{s}}$, accuracy $\epsilon$, and condition number $\kappa$.}
\end{table*}

\subsection{Noisy processors}\label{sec:persp_nisq}

On current processors with about one hundred or a few hundred physical qubits, QML mainly serves as a scientific testbed and as a tool for physical-layer processing. Reservoirs, extreme learning machines, and structured entangled circuits can be executed at the 100-qubit scale without variational training (Sec.~\ref{sec:res_exp}), and they allow systematic studies of how inductive bias, noise, and concentration scale with system size. Kernels for group-structured data can be tested on real datasets, with test sets of sufficient size for statistical conclusions \cite{Glick2024Covariant,Agliardi2025Kernels}. Quantum processors can also generate data, for example samples from many-body dynamics, from which classical models learn (Sec.~\ref{sec:qdata_shadows}). The prerequisites for meaningful results at this stage are shot-efficient readout, encodings that avoid concentration, and benchmarking against well-tuned classical methods with ablations (Table~\ref{tab:checklist}).

\subsection{Early fault tolerance}\label{sec:persp_eft}

Logical qubits are expected to change the cost model. Once several copies of a state can be stored and processed coherently, protocols that are proven to reduce the number of experiments become feasible beyond the proof-of-principle scale, namely Heisenberg-limited Hamiltonian learning (Sec.~\ref{sec:qdata_hamiltonian}), learning with quantum memory from data produced by quantum simulation (Sec.~\ref{sec:qdata_memory}), and density-matrix exponentiation for small principal-component problems (Sec.~\ref{sec:linalg_qpca}). Their requirements differ substantially. The Bell measurement on two copies needs only Clifford gates and constant depth, while density-matrix exponentiation needs non-Clifford controlled swaps and a number of copies that grows with $t^2/\epsilon_{\mathrm{s}}$. These protocols require fast and accurate decoding, where ML already plays an important role \cite{Bausch2024AlphaQubit}, and resource estimates at the logical level that include data loading and readout.

\subsection{Fault tolerance}\label{sec:persp_ft}

With large fault-tolerant processors, phase-estimation-based methods for spectral analysis, matrix functions for structured problems that lack fast classical solvers, and generative models trained on data from quantum simulation become accessible. Here, computational speedups are possible for problems with quantum structure. For classical data, the cost of data input remains a limitation, since speedups require either data that are generated by a quantum process or structured access that does not depend on generic QRAM (Sec.~\ref{sec:data_qram}).

\subsection{Open problems}\label{sec:persp_open}

The following open problems are considered important for the further development of the field. The limitations of the individual model families are summarised in Fig.~\ref{fig:families}.
\begin{enumerate}
\item Natural problems with provable separations for classical data: The known computational separations for classical records rest on cryptographic structure \cite{LiuArunachalamTemme2021,Pirnay2023Density}. Recent results replace this structure by natural input distributions \cite{Lewis2026} or by quantum-generated labels \cite{Molteni2026}, but they assume quantum examples or labels from quantum processes. Finding learning problems of practical relevance whose structure matches efficient quantum computation, for example group-theoretic or physical symmetry \cite{Glick2024Covariant}, is the main theoretical challenge of the CQ setting.
\item Trainable models that are not classically simulable: The evidence that many BP-free models are simulable \cite{Cerezo2025Simulability,Bermejo2026QCNN} calls for model classes whose trainability does not come from confinement to a small subspace, together with explicit arguments for their classical hardness. Generative models with these properties have been reported in a preprint \cite{Huang2025Generative}, and their extension to data of practical relevance remains to be examined.
\item Quantum data pipelines: The exponential separations discussed above concern quantum data \cite{Huang2022Science}. Their use in applications requires transducers from sensors and simulators to processors, quantum memories that store several copies, and protocols that are robust to the noise of the interface \cite{Xia2021SLAEN,Senanian2024Microwave}.
\item Small-data and few-parameter learning: A rigorous comparison of quantum models with strong classical small-data methods, such as Gaussian processes and kernels with physical priors, is not yet available. Theory that links the sample complexity of quantum models to the structure of the data would clarify this regime \cite{Caro2022Generalization,Banchi2021Generalization}.
\item Benchmarks and reporting standards: Shared benchmark suites with tuned classical baselines, datasets with controllable structure, and consistent reporting of shot budgets, mitigation overheads, and ablations are required (Table~\ref{tab:checklist}). Benchmarks built from quantum data would test the QQ and QC settings directly.
\item Figures of merit beyond accuracy: Energy, latency, and robustness of quantum learning pipelines have not been measured systematically. End-to-end accounting, including classical control and post-processing, is required before such benefits can be claimed.
\item Co-design of artificial intelligence and quantum hardware: ML is already used for the decoding, calibration, and compilation of quantum computers and for the recovery of configurations in hybrid simulation workflows \cite{Bausch2024AlphaQubit,Patra2026QCSC,Alexeev2025AI4QC}. Conversely, quantum computers may produce training data, such as accurate simulations of molecules and materials, that are difficult to obtain classically. This exchange may provide near-term benefits to both fields.
\end{enumerate}

\section{Conclusions}\label{sec:conclusions}

This review has discussed QML from its physical principles to its relevance for practical learning problems. The Born rule makes quantum models with a single encoding step linear in the encoded state, measurement makes every output a statistical estimate, the Holevo bound limits what can be read out, many noise processes contract states, and concentration of measure suppresses gradients and kernel values in sufficiently random circuits. These principles explain why the early exponential speedups for classical data depended largely on data-access assumptions, why unstructured variational models and fidelity kernels do not scale favourably, and why many structured models that can be trained are classically simulable.

The same principles also identify the settings in which quantum learning has stronger theoretical and experimental support. When the data are quantum, coherent quantum memory and entangled measurements provide exponential savings in the number of experiments. These savings are proven for specified task families and supported by finite-size experiments. Hamiltonian learning and entanglement-assisted sensing improve precision in a physically measurable way, and classical ML has become an important tool for building and operating quantum computers. For classical data, provable separations hold under cryptographic assumptions, in restricted access models, or for quantum-generated labels. The studies reviewed here, including hardware experiments with more than one hundred qubits, do not establish a general practical advantage over strong classical baselines.

From a practical perspective, a quantum model is a candidate when the data are of quantum origin, when weak physical signals are processed before detection, when the data have structure that matches quantum interference, or when samples and parameters are scarce. In each case, the comparison should be made against the strongest classical method for that regime at equal resources. Whether quantum computers will learn from practical classical data more efficiently or more accurately than the best classical methods is an open scientific question. Progress on this question requires precise definitions, strong baselines, and explicit resource accounting. On this basis, the co-design of quantum devices and learning algorithms is likely to provide new scientific tools, first for understanding quantum systems and, in the longer term, possibly for a wider range of data.

\raggedbottom
\section*{List of Abbreviations}
{\raggedright\noindent
\makebox[1.5cm][l]{BP}Barren plateau\\
\makebox[1.5cm][l]{HHL}Harrow-Hassidim-Lloyd algorithm\\
\makebox[1.5cm][l]{IQP}Instantaneous quantum polynomial\\
\makebox[1.5cm][l]{ML}Machine learning\\
\makebox[1.5cm][l]{NISQ}Noisy intermediate-scale quantum\\
\makebox[1.5cm][l]{NMR}Nuclear magnetic resonance\\
\makebox[1.5cm][l]{NV}Nitrogen-vacancy\\
\makebox[1.5cm][l]{OTOC}Out-of-time-order correlator\\
\makebox[1.5cm][l]{PAC}Probably approximately correct\\
\makebox[1.5cm][l]{PQC}Parameterised quantum circuit\\
\makebox[1.5cm][l]{qPCA}Quantum principal component analysis\\
\makebox[1.5cm][l]{QCNN}Quantum convolutional neural network\\
\makebox[1.5cm][l]{QELM}Quantum extreme learning machine\\
\makebox[1.5cm][l]{QML}Quantum machine learning\\
\makebox[1.5cm][l]{QRAM}Quantum random-access memory\\
\makebox[1.5cm][l]{QRC}Quantum reservoir computing\par}

The labels CC, CQ, QC, and QQ denote the settings defined by classical (C) or quantum (Q) data and processing (Sec.~\ref{sec:data_settings}).

\section*{Data and Code Availability}
This is a review article, and it does not report new data or code.

\section*{Acknowledgement}
The authors thank Prof. Lajos Hanzo, University of Southampton, for his kind suggestions, which improved this article. They also thank researchers at IBM and KTH for valuable feedback and discussions at various events. The artificial intelligence assistant Claude (Anthropic) was used for language editing and for generating the TikZ code of the figures.

This work was supported by the European Union under the MULTIPLY-6G project (No.~101293106) and the QUEST-6G project (No.~101292676). G.~Fodor was also supported by the Swedish Foundation for Strategic Research (SSF) under grant FUS21-0004 for the SAICOM project. The authors thank the KTH Library for support with publication fees, where applicable.

\bibliographystyle{IEEEtran}
\bibliography{reference}

\end{document}